\documentclass[aip vbcbv,jcp,reprint,superscriptaddress]{revtex4-2}

\usepackage{amsmath}
\usepackage{amssymb}
\usepackage{bm}
\usepackage{graphicx}
\usepackage{xcolor}
\usepackage{url}
\usepackage{tikz}
\usepackage{dcolumn}

\newcommand{\Liouvillian}{\mathcal{L}}

\newcommand{\Diss}{\mathcal{D}}

\begin{document}

\title{Recovering Correlated Noise from Nonlinear Spectra: Geometric Inversion in an Exciton Dimer}

\author{Eric R. Bittner}
\email{ebittner@central.uh.edu}
\affiliation{Department of Physics, University of Houston, Houston, Texas 77204, USA}
\affiliation{Institut Courtois \& D\'epartement de physique, Universit\'e de Montr\'eal, 1375 Avenue Th\'er\`ese-Lavoie-Roux, Montréal, Qu\'ebec H2V~0B3, Canada}

\author{Carlos~Silva-Acu\~na}
\email{carlos.silva@umontreal.ca}
\affiliation{Institut Courtois \& D\'epartement de physique, Universit\'e de Montr\'eal, 1375 Avenue Th\'er\`ese-Lavoie-Roux, Montréal, Qu\'ebec H2V~0B3, Canada}
\affiliation{School of Chemistry and Biochemistry, Georgia Institute of Technology, 901 Atlantic Drive, Atlanta, GA~30332, United~States}
\affiliation{Departamento de F\'isica Aplicada, Centro de Investigaci\'on y de Estudios Avanzados del Instituto Polit\'ecnico Nacional (CINVESTAV), 97310 M\'erida, Yucat\'an, M\'exico}

\begin{abstract}
We study inverse recovery of open-system models from complex nonlinear
optical spectra. We combine the Spectral Autodiff Kernel Expansion (SAKE),
automatic differentiation, Duhamel response derivatives, and local pathway
transport to guide parameter updates, and compare the resulting optimization
trajectory with a fixed-endpoint geodesic in the state--generator metric. Our
benchmark is a four-state $su(2)\otimes su(2)$ excitonic dimer with coherent
coupling, incoherent single-exciton transfer, local dephasing, population
relaxation, and a biexciton term. Starting from a deliberately displaced model,
a third-order local expansion recovers a known four-parameter synthetic truth
from combined complex rephasing and nonrephasing spectra at three waiting
times. In a second synthetic test, the full complex double-quantum-coherence
(DQC) spectrum alone recovers both the local dephasing scale and the sign and
magnitude of correlated site-energy fluctuations, although linear absorption
is insensitive to the correlation in this limit. Together, these results
provide a computational proof of principle for derivative-guided spectral
model refinement, geometric comparison of routes through model space, and
extraction of environmental information from nonlinear spectra. A natural next
step is to apply this framework to measured spectra and assess practical
identifiability and robustness to model misspecification.
\end{abstract}


\maketitle

\section{Introduction}
\label{sec:introduction}

Multidimensional optical spectroscopy probes coupled electronic dynamics by
correlating excitation, population evolution, and detection. In two-dimensional
electronic spectroscopy (2DES), the complex response reflects coherences,
population transfer, relaxation, and excited-state
absorption~\cite{Jonas2003,Cho2008,Abramavicius2009Multidimensional,Jonas2018}.
Complementary electronic--vibrational measurements add vibrational signatures
of nuclear motion and have been used to track excitation transfer in
light-harvesting complex II~\cite{OliverLewisFleming2014TwoDEV,Lewis2016LHCII}.
Interpreting these spectra requires a dynamical model that accounts for the
molecular Hamiltonian and the dissipative processes active during the
experiment. The forward problem maps these microscopic ingredients to a
frequency-resolved response; the inverse problem uses that response to refine
the model. Joint fits of complementary spectra have, for example, constrained
exciton and charge-transfer models of the photosystem II reaction
center~\cite{Novoderezhkin2007Stark}. A recent theoretical study of DNA showed
that conformational disorder can make exciton splitting alone insufficient to
distinguish an intact duplex from one with a single mismatch; cross-peak
amplitudes and dephasing provide additional signatures~\cite{Zulkarnine2026DNAMismatch}.
More generally, in nonlinear least squares, the differential of the prediction
map identifies which combinations of model parameters the data can constrain
locally~\cite{Transtrum2011Geometry}.

In practice, refining a model can require many forward calculations and
often relies on trial and error, physical intuition, or estimates from separate
calculations. Local derivatives of the predicted response offer a systematic
way to guide parameter updates. Such an approach must preserve the complex
response and its pathway structure while distinguishing changes in the
predicted spectrum from changes in how pathways are represented between
neighboring models. The detection scheme also matters: coherent-field and
population-detected 2DES can show different apparent dephasing for the same
underlying dynamics~\cite{paiva2026detection}.

A key question is whether optical spectra can reveal correlations between
site-energy fluctuations. In the dimer studied here, linear absorption is
insensitive to this correlation in the pure-dephasing limit, whereas the
double-quantum-coherence (DQC) linewidth depends on it. Previous studies have
used DQC to probe multiexciton structure and examined signatures of correlated
fluctuations in aggregate spectra~\cite{Kim2009DQC,AbramaviciusMukamel2011Correlated}. The broader problem of detecting and measuring exciton delocalization in photosynthetic light harvesting, including effects of decoherence and nuclear-coordinate dependence, has been reviewed by Scholes and Smyth~\cite{ScholesSmyth2014Delocalization}.
The sensitivity of a predicted spectrum to model parameters offers a
general differential-geometric view of local identifiability~\cite{Transtrum2011Geometry}.
Here, we construct a spectral-response geometry from derivatives of our
forward model; its null directions identify parameter changes to which a given
measurement is insensitive. In Sec.~\ref{sec:dqc-correlated-dephasing}, we use
this construction to identify linear absorption's blind direction and test
whether derivative-guided fitting can recover the correlation from synthetic
complex spectra.

Three developments underpin this work. The state--generator framework
represents an open-system model by its stationary state and dynamical
generator; the induced geometry defines a metric, a Levi-Civita connection,
and covariant transport on the space of admissible models~\cite{JCP2b}.
Related work developed parallel transport for pathway frames in
multidimensional spectra~\cite{BittnerSilvaAcunaLi2026PathwayTransport}. The
Spectral Autodiff Kernel Expansion (SAKE) combines automatic differentiation
of a parameter-dependent Liouvillian with Duhamel expansions to approximate
changes in nonlinear response near a reference model~\cite{bittner2026sakespectralautodiffkernel}.
Here, we introduce SAKE-DT (Spectral Autodiff Kernel Expansion for
Duhamel Transport), which uses parallel transport to align local pathway
frames and form pathway-resolved response maps. In the inverse benchmarks
reported here, both optimizers use the same third-order Duhamel response
expansion and direct-spectrum acceptance check; SAKE-DT parameterizes its
trial updates in geodesic coordinates of the selected physical-model metric.
We use pathway-frame transport to analyze how pathway coordinates change
along a route, separately from the summed-spectrum fit objective.

\begin{figure*}[t]
\includegraphics[width=\textwidth]{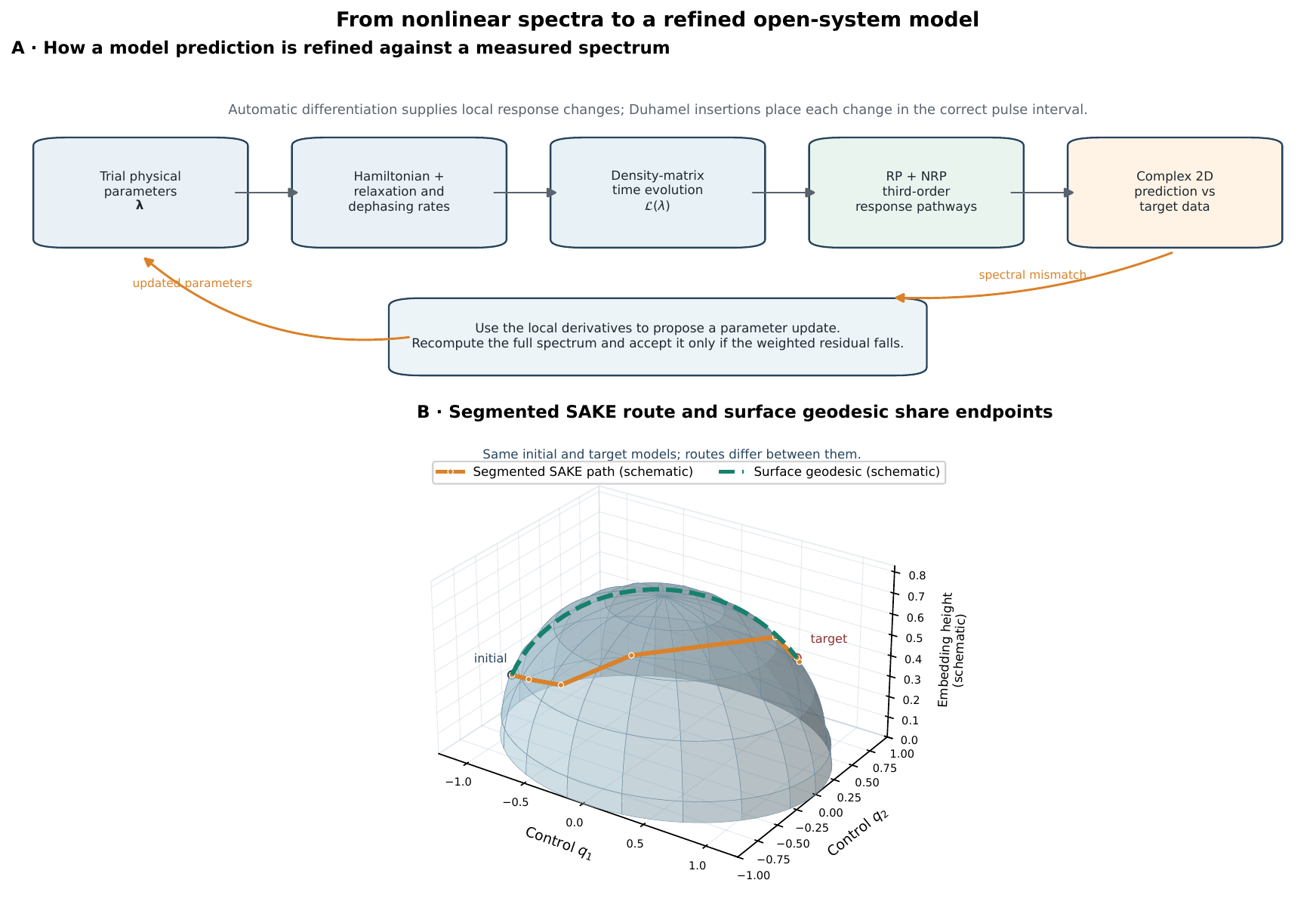}
\caption{Spectroscopy-oriented view of response-guided model refinement and model-space geometry. (a) Trial parameters define the Hamiltonian and dissipative rates, which generate density-matrix evolution and RP/NRP response pathways. Automatic differentiation and Duhamel insertions estimate local changes in the complex 2D spectrum; a proposed parameter update is retained only after direct full-spectrum evaluation reduces the weighted mismatch to the target. (b) A schematic ellipsoid hemisphere parameterized by two controls $q_1$ and $q_2$; its height is an embedding coordinate, not a third model parameter. The segmented orange SAKE path and dashed green surface geodesic connect the same initial and target points; both routes are illustrative. Pathway-frame transport aligns optical-response bases, whereas covariant transport acts on tangent directions of the physical-model manifold. The benchmark geodesic uses the pullback metric from the normalized Hamiltonian and Lindblad-jump embedding described in Sec.~\ref{sec:protocol}.}
\label{fig:refinement-geometry}
\end{figure*}

We apply these tools to inverse recovery: local Duhamel expansions propose
parameter updates, and direct evaluation of the full spectra determines
whether each update reduces the discrepancy from a synthetic target. Because
a sequence of locally effective updates need not be the shortest route through
model space, we compare the accepted optimization trajectory with a
fixed-endpoint geodesic joining the initial and recovered models under the
state--generator metric. By parallel-transporting the pathway frames along
each route, we can track how the response is redistributed among pathways
while separating that evolution from arbitrary changes of basis. The geodesic
is a route comparison under this metric; it neither defines the spectral-fit
objective nor selects the fitted endpoint. Figure~\ref{fig:refinement-geometry}
summarizes this workflow and distinguishes pathway-frame transport from
covariant transport on the model manifold.

Our tests use a four-state $su(2)\otimes su(2)$ excitonic dimer with
coherent intersite coupling, incoherent transfer between the single-excitation
states, population relaxation, and a biexciton term. The primary recovery
benchmark includes independent local site-dephasing rates; a separate DQC test
replaces these with correlated site-energy fluctuations. We generate synthetic
complex 2D spectra at three waiting times and start from a deliberately
displaced parameter set. Third-order local response expansions guide recovery
of a prescribed four-parameter truth. We evaluate the recovered endpoint and
accepted trajectory against direct spectral calculations, compare recentered
predictions with common-start SAKE and parallel-transport reconstructions, and
compute the fixed-endpoint geodesic joining the initial and recovered models.

Together, these synthetic tests assess whether local response derivatives
can guide spectral model refinement and whether pathway transport and
state--generator geometry clarify the resulting model-space routes.
The reported recoveries use matched synthetic models and one
controlled noise realization per target. They do not establish practical
identifiability from experimental spectra, robustness to model
misspecification, or performance with non-Markovian dynamics. The
simulations also omit finite pulse envelopes, static disorder, and
uncertainty in experimental phase and calibration.

\section{SAKE, Automatic Differentiation, and Covariant Transport}
\label{sec:theory}

We pose spectral model refinement as an inverse problem: infer a model's
Hamiltonian and dissipative parameters from its response. At each iteration, a
local SAKE expansion proposes a parameter update, while a global objective
evaluates candidate models against the target spectra. This separates the local
approximation used to propose a step from the full response used to assess it.

The resulting path through parameter space is an optimization trajectory, not
time evolution under the Liouvillian. Parallel transport aligns pathway frames
along a specified route, while the state--generator metric provides a
geometric basis for comparing routes. Neither parallel transport nor a
geodesic defines the spectral-fit objective or selects its fitted endpoint.

\subsection{Pathway-coordinate representation and SAKE}

SAKE (Spectral Autodiff Kernel Expansion) uses automatic differentiation
and Duhamel derivatives to transport pathway-resolved responses from a
reference model~\cite{bittner2026sakespectralautodiffkernel}. For the
following construction, fix the waiting time and phase-matching sector.
Let $x=(\omega_1,\omega_3)$ denote a sampled pixel and let
$P(\bm q)$ be a matrix whose $p$th column stacks the vectorized
Liouville-space response of pathway $p$ over all pixels, with the grid
quadrature weights. Each column is the final pathway state after the
detection-frequency resolvent and before optical readout. We retain
$r$ linearly independent columns at the reference $\bm q=0$, using a
rank-revealing selection. These columns of $P_0=P(0)$ form the
\emph{pathway basis}. The basis is built from the model, before taking
the dipole trace that gives the complex pathway signals. In particular,
the reference spectrum is the sum of its retained Liouville pathways,
\begin{equation}
S_{\mathrm{ref}}(x)=\sum_{p=1}^{r} S_p(x;0).
\label{eq:reference-pathway-sum}
\end{equation}
Each $S_p(x;0)$ is a complex spectral contribution over the full grid.
Typically, each term corresponds to an irreducible double-sided Feynman
diagram contributing to the total response. We denote the $r$-component
all-ones column vector by $\bm 1_r$; multiplying a pathway vector by
$\bm 1_r^T$ sums its components.

For impulsive excitation, the third-order response depends on the delays
between pulses. Under the rotating-wave approximation (RWA), each interaction
retains the resonant positive- or negative-frequency dipole component. Phase
matching selects the rephasing (RP), nonrephasing (NRP), or double-quantum
(DQC) sector:
\begin{equation}
\begin{aligned}
\bm{k}_{s,\mathrm{RP}}&=-\bm{k}_1+\bm{k}_2+\bm{k}_3,\\
\bm{k}_{s,\mathrm{NRP}}&=+\bm{k}_1-\bm{k}_2+\bm{k}_3,\\
\bm{k}_{s,\mathrm{DQC}}&=+\bm{k}_1+\bm{k}_2-\bm{k}_3.
\end{aligned}
\label{eq:phase-matching-sectors}
\end{equation}
\begin{widetext}
The RWA expansion contains eight double-sided Liouville pathways: three each
in the RP and NRP sectors (ground-state bleaching, stimulated emission, and
excited-state absorption), plus two DQC pathways. For RP and NRP, $\tau_2$
denotes the population-waiting interval; in DQC, it is the double-quantum
coherence interval. Figure~\ref{fig:dimer-pathways} sketches the three RP and
three NRP pathway classes. The ESA pathways access the biexciton manifold.

Let $\tau_1$, $\tau_2$, and $\tau_3$ denote the first coherence, waiting, and
detection intervals, respectively. The time-domain contribution from pathway
$p$ is
\begin{equation}
R_p^{(3)}(\tau_3,\tau_2,\tau_1)=
\operatorname{Tr}\!\left[
\mu\,e^{\Liouvillian\tau_3}\mathcal{J}_{3,p}
 e^{\Liouvillian\tau_2}\mathcal{J}_{2,p}
 e^{\Liouvillian\tau_1}\mathcal{J}_{1,p}\rho_0
\right],
\label{eq:third-order-time-response}
\end{equation}
where $\mathcal{J}_{j,p}$ is the signed, RWA-selected dipole interaction for
pulse $j$ in pathway $p$. The response in sector $a$ is
$R_a^{(3)}=\sum_{p\in a}R_p^{(3)}$. For RP and NRP, the two-dimensional
spectrum is obtained by Fourier transforming the first and third intervals:
\begin{equation}
S_a^{(3)}(\omega_3,\tau_2,\omega_1)=
\int_0^\infty d\tau_1\int_0^\infty d\tau_3\,
R_a^{(3)}(\tau_3,\tau_2,\tau_1)
 e^{i\omega_3\tau_3+i\sigma_a\omega_1\tau_1},
\qquad
\sigma_{\mathrm{RP}}=-1,\quad \sigma_{\mathrm{NRP}}=+1.
\label{eq:two-dimensional-fourier-transform}
\end{equation}
\end{widetext}

To compare the same pathway labels at a nearby model, we solve a
least-squares projection in the reference basis. In the stored
transpose convention,
\begin{equation}
T(\bm q)^T=P_0^+P(\bm q),\qquad
P(\bm q)=P_0T(\bm q)^T+R(\bm q),
\label{eq:pathway-projection}
\end{equation}
where $P_0^+$ is the pseudoinverse and $R$ is the part outside the
reference span. For the RP and NRP dimer calculations, frames are
built separately for each sector and fixed waiting time, retaining the
three GSB, SE, and ESA pathway channels. The discarded component $R$
and the resulting spectral reconstruction error quantify the limits of
this fixed-reference representation; invertibility of $T$ alone does not.
Taking the same optical readout at both model points gives the pathway-signal relation
\begin{equation}
\bm S(x;\bm q)\simeq T(\bm q)\,\bm S(x;0).
\label{eq:pathway-signal-vector}
\end{equation}
Here $\bm S(x;\bm q)$ is the column vector of $r$ model pathway
signals at pixel $x$. Explicitly,
$S_p(x;\bm q)\simeq\sum_{p'}T_{pp'}(\bm q)S_{p'}(x;0)$.
The diagonal elements change the complex weights of the reference
contributions, and the off-diagonal elements mix different Liouville
pathways. The same coefficient matrix acts at every pixel in the
sampled grid. If $B_0$ stacks the
transposes of $\bm S(x;0)$ as its rows, the predicted total complex
spectrum of the retained pathways is
\begin{equation}
S_{\mathrm{SAKE}}(\bm q)=B_0\,T(\bm q)^{T}\bm{1}_r.
\label{eq:sake-signal}
\end{equation}
The pathway map is exactly invertible at the reference, where $T(0)=I_r$,
and remains invertible locally by continuity. An exact change of basis
between two full-rank frames requires a shared span. When the span changes,
$R(\bm q)$ measures the loss incurred by representing the displaced
pathways in the fixed reference basis, even if the square coefficient
matrix remains invertible.

The experimental target $Y_j$ at waiting time $t_{2,j}$ is the summed
complex spectrum. In the synthetic benchmark the direct truth model
supplies this target. The inverse fit finds a model whose summed
response matches $Y_j$ and builds a path of accepted model points
from the reference to that fitted model. Along the path we recenter
the pathway expansion, treating each accepted model as the reference
for the next local map. If $T_k$ maps the pathway vector from the
accepted point $\bm q_k$ to $\bm q_{k+1}$, then successive
deformations of the initial response are represented by
\begin{equation}
\bm S(x;\bm q_K)\simeq
T_{K-1}\cdots T_1 T_0\,\bm S(x;0).
\label{eq:sake-path-product}
\end{equation}
The product is a transported reconstruction, with projection and
truncation errors that can accumulate. The fit uses a fresh local
reference at each accepted point.

SAKE approximates the parameter dependence of this coefficient map with a
local Taylor expansion. For a chart centered at $\bm q_c$, and displacement
$\delta\bm q=\bm q-\bm q_c$, the third-order form is
\begin{align}
T(\bm q_c+\delta\bm q)={}&T_0+
\sum_\mu \delta q_\mu T_\mu+
\frac{1}{2}\sum_{\mu\nu}\delta q_\mu\delta q_\nu T_{\mu\nu}\nonumber\\
&+\frac{1}{6}\sum_{\mu\nu\kappa}
\delta q_\mu\delta q_\nu\delta q_\kappa T_{\mu\nu\kappa}\nonumber\\
&+\mathcal{O}\!\left(\|\delta\bm q\|^4\right).
\label{eq:sake-expansion}
\end{align}
This transport law supplies the constraint in the local inverse problem.
At a current model $\bm q_c$, a trial displacement $\delta\bm q$
must predict the data through the pathway sum
\begin{equation}
\widehat S_j(\delta\bm q)=
\sum_{a\in\{\mathrm{RP},\mathrm{NRP}\}}
B_{c,ja}\,[T^{(3)}_{c,ja}(\delta\bm q)]^T\bm 1_r ,
\label{eq:sake-trial-constraint}
\end{equation}
where $B_{c,ja}$ contains the current reference pathway spectra at
waiting time $t_{2,j}$ and in sector $a$.
Here $T^{(3)}_{c,ja}$ is the third-order expansion in
Eq.~\eqref{eq:sake-expansion}. The local optimizer minimizes
$\sum_j\|\widehat S_j(\delta\bm q)-Y_j\|_F^2$ over admissible
displacements within the trust region. The pathway mixing
coefficients are therefore tied to a common physical parameter
update across all pixels, sectors, and waiting times.
The same principle applies to SAKE-DT, which uses the
state--generator geometry to parameterize trial displacements where
specified below. Each proposal is checked against direct full-model
spectra, which control acceptance and define the reported endpoint
fit. The global least-squares objective is
\begin{equation}
\mathcal{E}_{\mathrm{data}}(\bm q)=
\frac{\displaystyle\sum_j
\left\|S_{\mathrm{comb}}(\bm q;t_{2,j})-Y_j\right\|_F^2}
{\displaystyle\sum_j \|Y_j\|_F^2}.
\label{eq:global-objective}
\end{equation}
The complex Frobenius norm includes real and imaginary response components
at every sampled frequency pixel. Trust-region proposals are chosen to reduce
this global data mismatch; they are numerical model updates, not a physical
equation of motion.

\subsection{Autodifferentiated Liouvillian derivatives and Duhamel response}

Automatic differentiation (AD) evaluates derivatives by propagating the
chain rule through the elementary operations in a numerical program. Unlike
finite differences, it does not estimate derivatives from perturbed function
values and therefore avoids a step-size truncation error; unlike symbolic
differentiation, it operates directly on the implemented numerical
construction~\cite{GriewankWalther2008,Baydin2018,Abbott2021}. For open quantum dynamics, differentiable
implementations of master-equation solvers provide a practical route to
parameter gradients of Lindblad models~\cite{Craig2024DiffLindblad,Gautier2025Dynamiqs}.
Differentiable forward models have also been used for dynamic parameter
retrieval in time-resolved terahertz spectroscopy~\cite{Peng2026THzAD}.

In the present implementation, the parameter-dependent Liouvillian is built
from the Hamiltonian commutator and rate-weighted dissipators as a
computational graph of the scaled controls. AD is applied to this generator
construction to obtain first-, second-, and third-order tensors
$\partial_\mu\Liouvillian$, $\partial_{\mu\nu}\Liouvillian$, and
$\partial_{\mu\nu\kappa}\Liouvillian$. We do not differentiate the complete
nonlinear-spectrum calculation as one black-box program. Instead, these
explicit generator derivatives are inserted into Duhamel expansions of the
propagators and frequency-domain response, which makes the order and location
of each perturbation in the optical pathway explicit~\cite{bittner2026sakespectralautodiffkernel}.
For example, for a constant generator $\Liouvillian(\bm q)$,
\begin{equation}
\partial_\mu e^{\Liouvillian t}
=\int_0^t e^{\Liouvillian(t-s)}
(\partial_\mu\Liouvillian)
e^{\Liouvillian s}\,ds .
\label{eq:duhamel-first}
\end{equation}
Higher derivatives contain the ordered multiple insertions of generator
derivatives, together with derivatives of the generator itself. The same
response construction carries these derivatives through the pathway
interactions, waiting-time propagation, and frequency-domain resolvents.
Thus AD supplies derivatives of the physical generator, while the Duhamel
construction propagates them to derivatives of the pathway-coordinate map.
The resulting local expansion is checked against direct spectral evaluation;
its accuracy is controlled by truncation order and the distance from the chart
center, and it is not assumed to remain valid over an arbitrarily large
parameter displacement.

For a spectroscopist, the computational sequence is straightforward: specify a trial Hamiltonian and relaxation/dephasing rates, calculate its RP and NRP third-order response, compare the predicted complex spectrum with the measured map, and update the model parameters. Automatic differentiation supplies local derivatives of the implemented Liouvillian; the Duhamel expansion carries these perturbations through the successive optical intervals. These derivatives provide an efficient local prediction of how each spectral feature responds to a parameter change. A trust-region step~\cite{NocedalWright1999} proposes a new model, but the full complex spectrum is recalculated to decide whether that step improves agreement.

The term parallel transport is used in two related but distinct senses in this work. In the SAKE pathway construction, pathway-frame transport aligns reduced RP/NRP response bases so their coefficients can be compared as the model changes. On the physical-model manifold, covariant parallel transport instead compares tangent directions at different parameter points. The geodesic is a fixed-endpoint route defined by the selected physical-model metric; it is a geometric comparison of routes, not the optimization rule that selects the best-fitting endpoint.

We scale the model parameters using a nonzero, user-chosen
characteristic scale $s_\mu$ with the same units as each control:
\begin{equation}
{q_\mu=\frac{\lambda^\mu-\lambda^\mu_{\mathrm{ref}}}{s_\mu},
\qquad s_\mu>0,}
\label{eq:scaled-controls}
\end{equation}
where $\bm\lambda_{\mathrm{ref}}$ is the reference parameter
vector. The scale need not equal the reference value, which may be zero;
it should reflect a meaningful parameter variation or numerical chart
scale. The primary benchmark uses the nonzero reference magnitudes for
$s_\mu$, while the correlated-dephasing fit uses $\gamma/0.02$ and $\xi$
as its dimensionless coordinates.

\subsection{Why parallel transport is needed}

Pathway coordinates at two parameter points do not automatically share the
same basis. A basis can rotate within its span or acquire arbitrary phases
without changing the represented physical subspace. Comparing raw coefficient
vectors point by point can therefore mix physical subspace change with a
change of basis convention. Parallel transport supplies a consistent rule for
comparing neighboring pathway frames along a specified route.

For a sampled pathway-state matrix $P_i$, a thin polar decomposition gives
$P_i=Q_iH_i$, where $Q_i^\dagger Q_i=I$ and $H_i$ is positive. Between
neighboring points, the overlap is
\begin{equation}
M_i=Q_{i+1}^\dagger Q_i=U_i\Sigma_iV_i^\dagger .
\end{equation}
The unitary polar factor $U_iV_i^\dagger$ defines the closest isometric
alignment of the neighboring frames. Composing these local alignments gives
the discrete path-ordered transport map. Singular values of the overlaps
diagnose subspace rotation and proximity to rank loss. Because the
orthonormal-frame map and the original pathway coefficients use different
coordinates, the implementation converts the transported map back to the raw
pathway coordinates using the positive polar factors $H_i$.

The SAKE and SAKE-DT optimization paths need not coincide. SAKE proposes
updates in scaled parameter coordinates, whereas SAKE-DT parameterizes trial
displacements using the state--generator metric. If the paths coincide, the
metric does not appreciably redirect the fit for this model and target; if
they differ, their separation shows how the metric changes the route under the
same spectral-fit objective. Along either route, pathway-frame parallel
transport lets us track how the complex response is redistributed among the
retained Liouville pathways. In the transport map, diagonal terms reweight
existing contributions, while off-diagonal terms quantify pathway mixing.
This reveals whether model changes alter pathway weights or mix pathways in
the predicted spectrum, apart from arbitrary basis rotations. Pathway-frame
transport is distinct from covariant transport of tangent vectors on the
physical-model manifold, discussed next.

\subsection{Physical metric, Christoffel symbols, and covariant transport}

A point in the state--generator representation is a compatible pair
$X(\bm q)=(\rho_\star(\bm q),\mathcal L(\bm q))$, where $\mathcal L$ generates
the dynamics and leaves $\rho_\star$ stationary, $\mathcal L\rho_\star=0$.
Varying the physical controls $\bm q$ traces a manifold of such models~\cite{JCP2b}.
A spectroscopic measurement maps each model to a response, and its derivative
tells us which changes in the model the spectrum can resolve. To compare routes
through model space, we equip the manifold with a metric. For the benchmark,
the Euclidean embedding $\Phi(\bm q)$ uses the normalized Hamiltonian and
Lindblad jump operators specified in Sec.~\ref{sec:protocol}. Its pullback
metric $G$ determines the Levi-Civita connection and hence the geodesic
equation. In coordinates,
\begin{equation}
G_{\mu\nu}(\bm q)=
\mathrm{Re}\left[
(\partial_\mu\Phi)^\dagger(\partial_\nu\Phi)
\right].
\label{eq:physical-metric}
\end{equation}

The benchmark metric is conditional on this specified embedding,
its normalization, and the chosen site-basis Hamiltonian and collapse
operators. We do not claim invariance under equivalent Lindblad
representations, such as unitary mixing of jump operators. Geodesic
paths and path energies reported below are therefore comparisons under
this fixed representation.

Equivalently, if $D\Phi$ is the Jacobian of a real-valued representation of
the benchmark embedding, then $G=(D\Phi)^T(D\Phi)$. This construction makes
the metric positive semidefinite; it is positive definite only when the
embedding Jacobian has full column rank. Numerical inversion and covariant
transport must therefore be restricted to a well-conditioned identifiable
tangent subspace if the metric is rank deficient or poorly conditioned.

For a positive-definite metric, the Levi-Civita Christoffel symbols are
\begin{equation}
\Gamma^\mu_{\nu\rho}
=\frac{1}{2}G^{\mu\sigma}
\left(
\partial_\nu G_{\sigma\rho}
+\partial_\rho G_{\sigma\nu}
-\partial_\sigma G_{\nu\rho}
\right).
\label{eq:christoffel}
\end{equation}
In the autodifferentiated geometry backend, the coordinate map is
differentiated to obtain its Jacobian and hence $G$. Automatic differentiation
of $G$ then supplies the three metric-derivative terms in
Eq.~(\ref{eq:christoffel}); linear solves with $G$ are preferable to an
explicit inverse in numerical implementations.

A parameter-space tangent vector $V^\mu(s)$ is parallel transported along
$\bm q(s)$ when its covariant derivative vanishes:
\begin{equation}
\frac{dV^\mu}{ds}
+\Gamma^\mu_{\nu\rho}(\bm q(s))
\frac{dq^\nu}{ds}V^\rho=0.
\label{eq:covariant-transport}
\end{equation}
This connection compensates for changes in the local metric coordinates and
defines path-dependent transport on the physical model manifold. Curvature
can make transport depend on the route, even when the endpoints are fixed.

Projector-based parallel transport also appears in slowly driven Lindbladian
dynamics. There, the projector $\Pi(s)$ onto the stationary subspace generates
transport through $[\dot{\Pi},\Pi]$~\cite{AvronFraasGrafGrech2012}. That
construction describes the evolution of physical stationary states. In our
pathway-frame construction, the analogous projector is $\Pi=QQ^\dagger$ onto
the optical pathway subspace built from the spectroscopic response. The two
constructions share a projected-derivative condition but act on different
subspaces.

A geodesic is a path with covariant acceleration zero,
\begin{equation}
\frac{d^2q^\mu}{ds^2}
+\Gamma^\mu_{\nu\rho}
\frac{dq^\nu}{ds}\frac{dq^\rho}{ds}=0.
\label{eq:geodesic-equation}
\end{equation}
For fixed endpoints, a geodesic locally extremizes metric length and,
under constant metric-speed parameterization, minimizes the metric path-energy
functional
\begin{equation}
E[\bm q]=\frac{1}{2}\int_0^1
\dot{\bm q}^{\,T}G(\bm q)\dot{\bm q}\,ds .
\label{eq:path-energy}
\end{equation}
The metric length is
$L[\bm q]=\int_0^1\sqrt{\dot{\bm q}^{\,T}G(\bm q)\dot{\bm q}}\,ds$.
Cauchy--Schwarz implies $E\geq L^2/2$, with equality at constant metric
speed. This functional is a geometric route cost induced by the selected
state--generator metric; it is not a physical energy, a canonical action
specified by a dynamical Lagrangian, a spectral residual, measurement noise,
or computational time.

For $N$ equal parameter intervals, the midpoint discretization used in the
geodesic calculation is
\begin{align}
E_N&=\frac{N}{2}\sum_{i=0}^{N-1}
(\Delta\bm q_i)^T\nonumber\\
&\quad\times
G\!\left(\frac{\bm q_i+\bm q_{i+1}}{2}\right)
\Delta\bm q_i,\nonumber\\
\Delta\bm q_i&=\bm q_{i+1}-\bm q_i .
\label{eq:discrete-energy}
\end{align}
In the reported inverse-recovery comparison, we obtain the fixed-endpoint
route by minimizing the discrete path energy in Eq.~\eqref{eq:discrete-energy}.
We compute pathway-frame transport along that route using the discrete
polar-overlap construction above.

\section{Exciton-Dimer Test Model and Nonlinear Optical Response}
\label{sec:model}

We use a two-site exciton dimer as a nontrivial benchmark for SAKE and SAKE-DT. Although simple enough to follow pathway by pathway, the model includes coherent excitonic coupling, a biexciton, incoherent transfer, dephasing, and population relaxation—features that capture much of the salient physics of molecular aggregates. Dimer and related aggregate models are widely used to interpret molecular and multidimensional spectra~\cite{Kasha1963,Fleming2009,Abramavicius2009Multidimensional,HestandSpano2018,Mancal2010}. This benchmark omits explicit phonon modes; they could be added by extending the model’s Liouvillian without changing the underlying SAKE or SAKE-DT approach.

\subsection{Hamiltonian and dissipative dynamics}

We use a four-state site basis
$\{|00\rangle,|10\rangle,|01\rangle,|11\rangle\}$, containing the electronic
ground state, two single-site excitations, and the biexciton. This is the
minimal two-site instance of the exciton-manifold construction used in
molecular aggregate spectroscopy~\cite{Abramavicius2009Multidimensional,HestandSpano2018}.
In this basis,
the Hamiltonian is
\begin{align}
H={}&\omega_1|10\rangle\langle10|
+\omega_2|01\rangle\langle01| \nonumber\\
&+(\omega_1+\omega_2+\Delta_{\mathrm B})
 |11\rangle\langle11| \nonumber\\
&+J_{12}\bigl(|10\rangle\langle01|
+|01\rangle\langle10|\bigr).
\label{eq:hamiltonian}
\end{align}
Here, $\Delta_{\mathrm B}$ is the biexciton anharmonicity, denoted $U$ below. The single-excitation eigenfrequencies are $\omega_\pm=\bar\omega\pm\sqrt{(\Delta\omega/2)^2+J_{12}^2}$, where $\bar\omega=(\omega_1+\omega_2)/2$ and $\Delta\omega=\omega_2-\omega_1$. For equal site energies, these reduce to $\omega_0\pm J_{12}$. The biexciton frequency is $\omega_f=\omega_1+\omega_2+U$. For the benchmark parameters, $\omega_-/\omega_0=0.993$, $\omega_+/\omega_0=1.187$, and $\omega_f/\omega_0=2.12$. These transitions determine the main peak and excited-state-absorption locations in the 2D spectrum; Fig.~\ref{fig:dimer-pathways}(a) shows the corresponding level scheme and allowed optical transitions.

The density operator evolves under the trace-preserving Lindblad
generator~\cite{Gorini1976,Lindblad1976,Breuer2002}
\begin{align}
\Liouvillian\rho
&=-i[H,\rho]+\sum_\alpha\Diss[C_\alpha]\rho,\nonumber\\
\Diss[C]\rho
&=C\rho C^\dagger-\frac{1}{2}\{C^\dagger C,\rho\}.
\label{eq:lindblad}
\end{align}
The fixed population-relaxation channels lower either site excitation to the
ground state, including corresponding transitions from the biexciton
manifold. Incoherent transfer acts between the one-exciton states with
directional rates
\begin{align}
k_{1\to2}&=k_{12}e^{-\beta(\omega_2-\omega_1)/2},\nonumber\\
k_{2\to1}&=k_{12}e^{+\beta(\omega_2-\omega_1)/2}.
\label{eq:transfer}
\end{align}
Here, $\beta$ is the inverse temperature and $\Delta\omega=\omega_2-\omega_1$. The rates obey pairwise detailed balance for the uncoupled site energies, so transfer alone gives the stationary population ratio $p_{01}/p_{10}=e^{-\beta_{12}\Delta\omega}$. Because $J_{12}$ mixes the sites, these local transfer jumps do not generally impose Gibbs detailed balance in the coupled-energy eigenbasis. They instead describe relaxation based on the site energies.

Local site dephasing is represented by
\begin{align}
C_{\phi,1}&=\sqrt{\gamma_{\phi,1}}
 (|10\rangle\langle10|+|11\rangle\langle11|),\\
C_{\phi,2}&=\sqrt{\gamma_{\phi,2}}
 (|01\rangle\langle01|+|11\rangle\langle11|).
\label{eq:dephasing}
\end{align}
In the autodifferentiable Liouvillian, the rates multiply the dissipators directly; for positive rates, this is equivalent to the square-root jump-operator form shown above.

\subsection{Optical pathways and complex 2D spectra}

The positive-frequency dipole operator includes ground-to-single-exciton and
single-to-biexciton transitions,
\begin{align}
\mu^+&=\mu_1|10\rangle\langle00|+\mu_2|01\rangle\langle00| 
\nonumber \\
&+\xi_{\mathrm{ESA}}\left(
\mu_2|11\rangle\langle10|+\mu_1|11\rangle\langle01|
\right),  \\
\qquad \mu^-&=(\mu^+)^\dagger .
\label{eq:dipole}
\end{align}
Here $\xi_{\mathrm{ESA}}$ scales excited-state absorption. The dipole operator contains no direct ground-to-biexciton term, so one-photon linear absorption samples only the ground-to-single-exciton transitions. The DQC signal accesses $|11\rangle$ through two sequential dipole interactions, which create a double-quantum coherence between $|00\rangle$ and $|11\rangle$; the third interaction converts it to a detectable single-quantum coherence. The optical interaction superoperators retain the rotating-wave field labels and signed left or right action required by each third-order pathway~\cite{Mukamel1995,Cho2009,Hamm2011,Abramavicius2009Multidimensional}.

In the dimer benchmarks, the site transition dipoles are equal and
parallel, $\mu_1=\mu_2=1$. With this dipole convention, positive $J_{12}$
places most oscillator strength in the upper exciton, giving the H-type
aggregate case used here. The correlated-dephasing target uses
$J_{12}=0.036>0$.

\begin{widetext}
For a pathway $p$ in a phase-matched sector, the frequency-domain response is
constructed by applying the first-period resolvent, the second interaction,
the population-time propagator, and the third interaction and detection
resolvent. In the implementation this has the form
\begin{equation}
S_p(\omega_3,t_2,\omega_1;\bm q)=
\mathrm{Tr}\!\left[
\mu\,\mathcal{G}_3(\omega_3;\bm q)\mathcal{J}_{3,p}
e^{\Liouvillian(\bm q)t_2}
\mathcal{J}_{2,p}\mathcal{G}_{1,p}(\omega_1;\bm q)
\mathcal{J}_{1,p}\rho_0
\right],
\label{eq:pathway}
\end{equation}
where $\mathcal{J}_{j,p}$ are signed dipole interaction superoperators and
$\mathcal{G}_{1,p}$ and $\mathcal{G}_3$ are the damped resolvents defined by
the response convention in the code. Rephasing and nonrephasing pathways use
opposite signs of the excitation-frequency argument, while sharing the
detection-frequency convention. Their complex sector signals are
\begin{equation}
S_{\mathrm{RP}}=\sum_{p\in\mathrm{RP}}S_p,\qquad
S_{\mathrm{NRP}}=\sum_{p\in\mathrm{NRP}}S_p,\qquad
S_{\mathrm{comb}}=S_{\mathrm{RP}}+S_{\mathrm{NRP}}.
\label{eq:sectors}
\end{equation}
Both the absorptive and dispersive components are retained in the inverse fit.

Figure~\ref{fig:dimer-pathways}(b)--(g) sketches the complex-conjugate forms of the six third-order double-sided pathways contributing to the RP and NRP signals. This conventional emission-left drawing swaps the ket and bra branches and reverses each RWA field sign relative to the response convention used in Eqs.~(\ref{eq:pathway})--(\ref{eq:sectors}); it is a diagrammatic conjugation, and does not change the calculated spectra. The vertical lines track the ket and bra sides, while numbered arrows mark the three pulse interactions. GSB, SE, and ESA differ in the density-matrix state during the population interval and after pulse 3; ESA accesses the biexciton manifold, whereas GSB returns through the ground-state population.

\begin{figure*}[t]
\centering
\resizebox{\textwidth}{!}{

}
\caption{Four-level exciton dimer and third-order optical pathways, drawn in dimensionless units set by the uncoupled site-1 frequency $\omega_0=1$. (a) Ground state $|00\rangle$, exciton eigenstates $|e_-\rangle,|e_+\rangle$, and biexciton $|11\rangle$; energy levels are labeled by their Hamiltonian frequencies, defined in the text. (b)--(g) Complex-conjugate diagrams for RP and NRP GSB, SE, and ESA, shown with the conventional left-going emitted signal $k_s$. Relative to the response convention in the equations, conjugation swaps ket and bra and reverses the RWA field signs. The dashed connectors pair ket and bra states at each step. Gold/orange arrows denote $+$ RWA field components and green arrows denote $-$ components; the arrow placement identifies ket- versus bra-side action. Pulse numbers label the interactions, and $g/e/f$ denote ground/one-exciton/biexciton. Time increases upward. The waiting intervals are dimensionless, $\tau_j=\omega_0t_j$. Scaled labels leave all numerical parameters and calculations unchanged.}
\label{fig:dimer-pathways}
\end{figure*}
\end{widetext}

\section{Numerical Benchmarks and Applications}
\label{sec:benchmarks}

\subsection{Numerical Protocol}
\label{sec:protocol}

For the primary inverse-recovery test, we fit the four controls in
Eq.~(\ref{eq:scaled-controls}) to the combined complex RP+NRP response at
$t_2=(0.2,1.0,4.0)$. The initial guess is the baseline point
$\bm q=(0,0,0,0)$; the synthetic truth and recovered parameters are listed in
Table~\ref{tab:recovery}. Independent Gaussian noise is added to the real and
imaginary components, each with standard deviation $0.2\%$ of the target RMS
amplitude $A_{\rm rms}$, defined by
\begin{equation}
A_{\rm rms}=\left(\frac{1}{N}\sum_{j=1}^N|S^\star_j|^2\right)^{1/2}.
\label{eq:target-rms}
\end{equation}

For the geometric comparison, we hold the recovered endpoint fixed and compute
a geodesic in the state--generator metric defined in Sec.~\ref{sec:theory}.
The Hamiltonian and square-root Lindblad-jump embedding is normalized by the
mean site frequency, $\omega_{\mathrm{ref}}=1.09$. Fixed model parameters,
frequency grids, noise-generation details and seed, parameter bounds, and
geodesic discretization are reported in the Supporting Information.

We assess the method in two synthetic test cases using quantitative measures, rather than asking readers to judge agreement by eye from plotted 2D spectra. Section~\ref{sec:results} tests four-parameter recovery from noisy complex RP+NRP data: we report parameter errors and complex residuals, evaluate the direct spectrum at every accepted update, and compare local predictions with common-start pathway reconstructions and a fixed-endpoint geodesic. Section~\ref{sec:dqc-correlated-dephasing} tests recovery of the site-noise correlation: we analyze the spectral sensitivities and rank of the observable map, then compare DQC-only fits with joint fits to DQC and linear absorption for positive, negative, and zero correlations. Together, these tests assess parameter recovery, the limits of common-start pathway representations, and the ability of nonlinear spectra to reveal a microscopic noise correlation.

\subsection{Synthetic exciton-dimer recovery}
\label{sec:results}

\subsubsection{Synthetic complex-spectrum inverse recovery}

Table~\ref{tab:recovery} lists the initial parameters, synthetic truth, and
recovered endpoint. The direct-model relative complex residual falls from
$0.29859$ at the baseline initial point to $0.002746$ at the recovered
endpoint. This shows that the local SAKE charts can guide recovery of this
deliberately displaced four-parameter model under the stated synthetic
conditions. It does not establish practical identifiability for experimental
data or robustness across noise realizations.

Appendix~\ref{app:recovery-diagnostics} shows the starting and noisy
target spectra on a finer frequency grid than the one used for the fit.

\begin{table}[t]
\caption{Initial, truth, and recovered parameters for the synthetic
four-control inverse problem. The recovered values minimize the joint complex
RP+NRP residual to one noisy target realization.
Relative errors are computed against the synthetic truth; they are not uncertainty intervals.}
\label{tab:recovery}
\begin{ruledtabular}
\begin{tabular}{lcccc}
Parameter & Initial & Truth & Recovered & Rel. error (\%)\\
\hline
$J_{12}$ & 0.035000 & 0.025000 & 0.02499295 & 0.0282\\
$k_{12}$ & 0.006000 & 0.009000 & 0.00899731 & 0.0299\\
$\gamma_{\phi,1}$ & 0.008000 & 0.004250 & 0.00425050 & 0.0118\\
$\gamma_{\phi,2}$ & 0.012000 & 0.015750 & 0.01574435 & 0.0359
\end{tabular}
\end{ruledtabular}
\end{table}

\begin{figure*}[t]
\includegraphics[width=\textwidth]{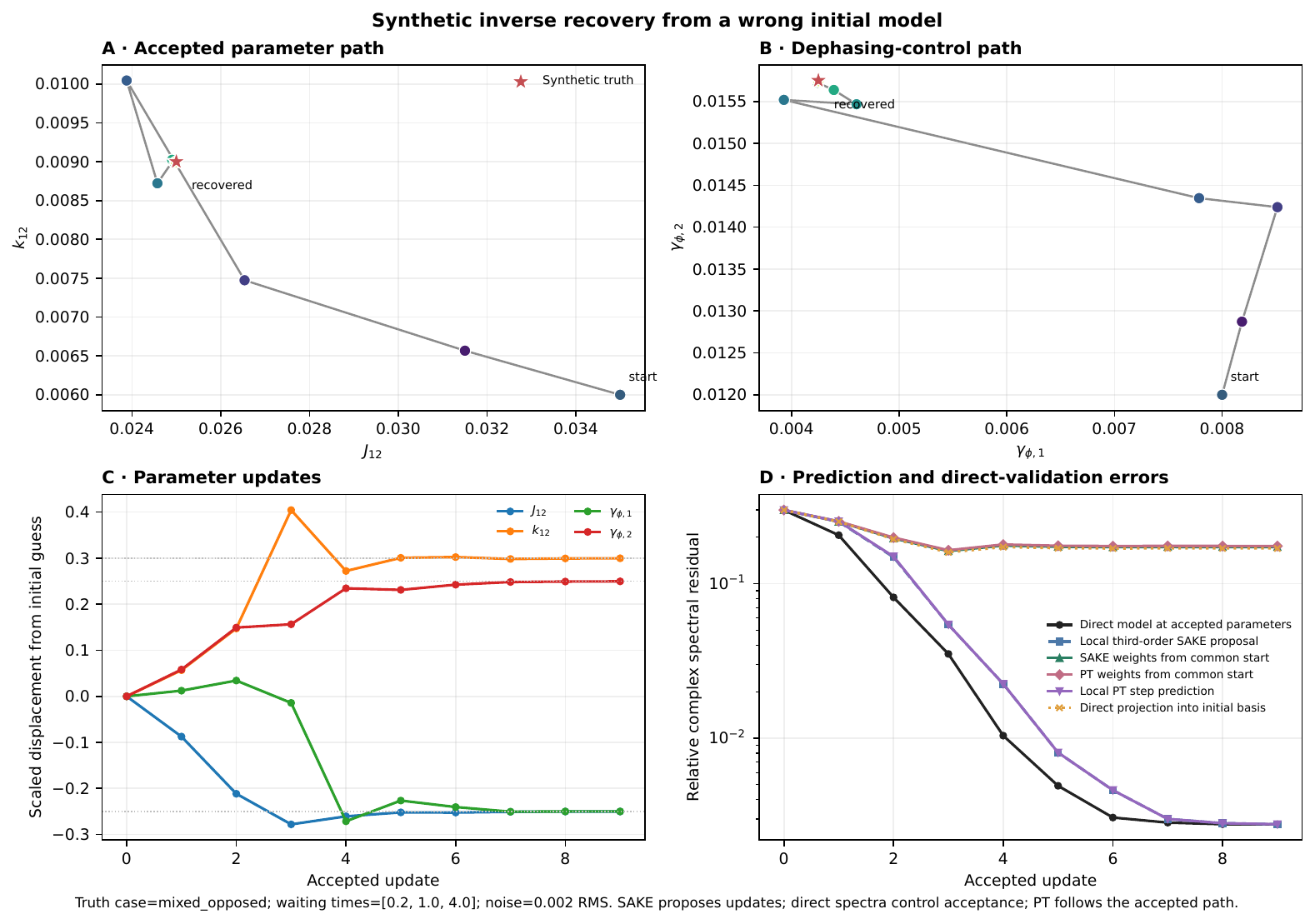}
\caption{Synthetic inverse recovery from the baseline model. Panels A and B
show projections of the accepted parameter sequence onto coherent coupling
and transfer, and onto the two local dephasing rates; the star marks the
synthetic truth. Panel C shows the four scaled control displacements along the
accepted SAKE updates. Panel D reports relative complex spectral residuals
for direct evaluation, local SAKE and parallel-transport predictions,
common-start coefficient maps, and direct projection into the initial
pathway basis. The joint target contains complex RP and NRP responses at
$t_2=(0.2,1,4)$ with 0.2\% componentwise Gaussian noise.}
\label{fig:inverse-path}
\end{figure*}

Figure~\ref{fig:inverse-path} summarizes the accepted parameter trajectory
and compares direct spectral evaluation with local and common-start
transport-based predictions. At each accepted update, the direct model is
evaluated at the proposed parameters; local third-order chart and local
transport predictions closely follow the target near the endpoint. Nine
updates are accepted. Common-start predictions have larger endpoint errors:
17.30\% for the accumulated SAKE map and 17.56\% for the common-start
parallel-transport map. Direct projection into the original reduced pathway
basis gives a 16.96\% error. This common-start discrepancy is a finite
initial-basis representation floor and is distinct from failure of the
recentered local fit. Figure~\ref{fig:pathway-mixing} in
Appendix~\ref{app:recovery-diagnostics} shows the corresponding
mixing coefficients in the reference pathway basis.

\subsubsection{Geodesic route between the initial and recovered models}

The accepted SAKE updates define one path, but parallel transport is
mathematically defined along a supplied path and does not require that path to
be a geodesic. We therefore compute a second route with the same initial model
and fixed recovered endpoint by minimizing Eq.~(\ref{eq:discrete-energy}) in
the metric of Eq.~(\ref{eq:physical-metric}). The 11-vertex geodesic has discrete metric path-energy
$1.14099\times10^{-3}$, compared with $1.14673\times10^{-3}$ for the
coordinate-straight path, a reduction of 0.5004\%. The maximum deviations
from coordinate-straight interpolation are 0.00756, 0.00980, 0.00423, and
$1.0\times10^{-7}$ in scaled $(q_k,q_{\phi,1},q_{\phi,2},q_J)$, respectively.
At 21 vertices, the discrete metric path-energy reduction is 0.5055\%,
and the coordinate deviations are stable to better than $2\times10^{-5}$ in
scaled controls.

The endpoint is unchanged by construction: its relative complex spectral
residual remains 0.2746\%. Residuals along the geodesic and coordinate-straight
routes are close in this example. Thus the geodesic gives a principled
shortest route under the stated state--generator metric, but the present result
does not show a meaningful improvement in spectral prediction or endpoint
recovery from imposing this post-fit path.

\begin{figure*}[t]
\includegraphics[width=\textwidth]{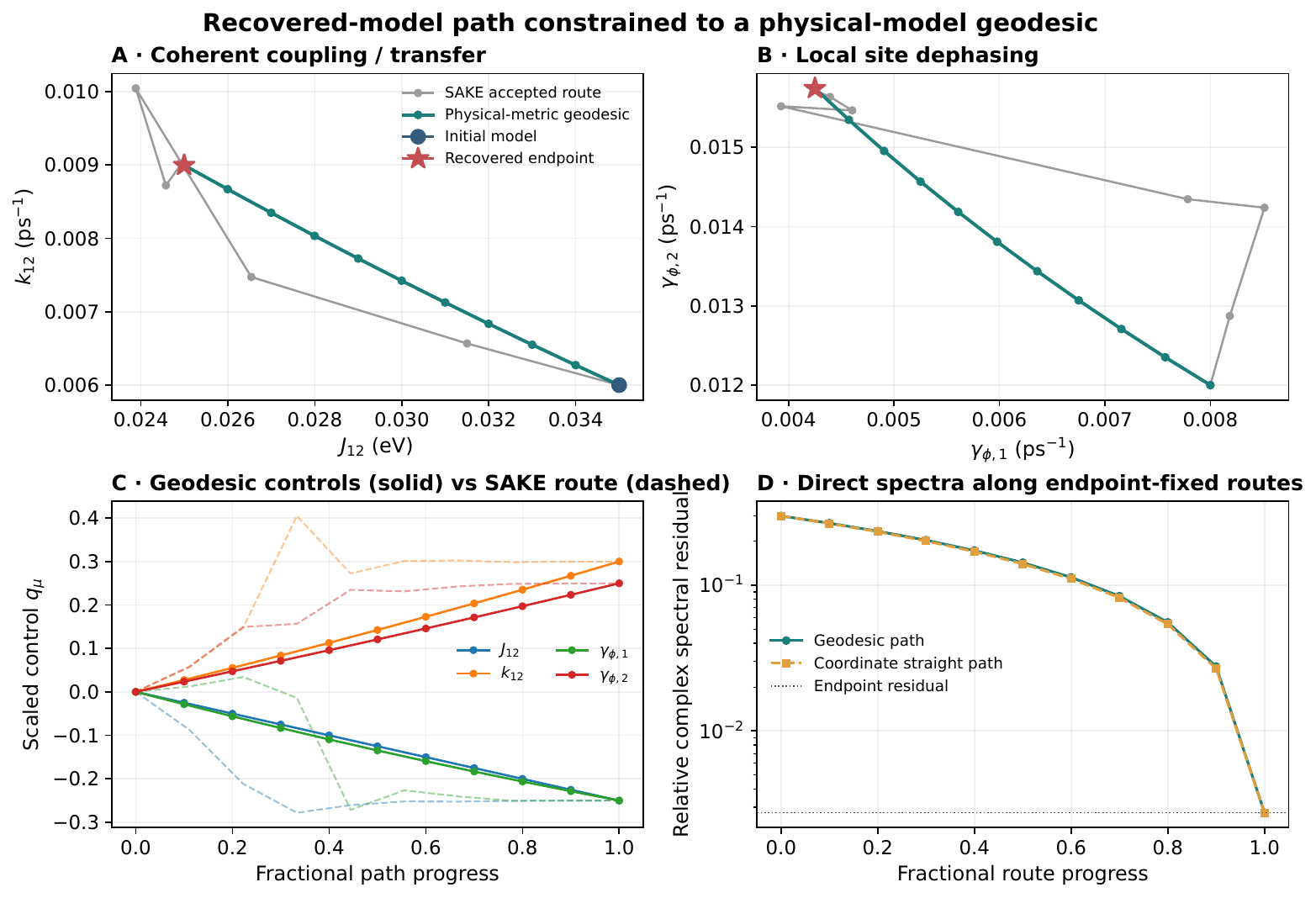}
\caption{Fixed-endpoint geodesic comparison for the synthetic inverse
recovery. The green route minimizes the discrete metric path-energy
functional induced by the Hamiltonian-plus-Lindblad-jump embedding; the gray
route is the accepted SAKE optimizer trajectory. Panels A and B show the
physical parameters along each route; panel C compares the scaled controls;
panel D compares direct complex spectral residuals along the geodesic and
coordinate-straight route. Both routes start at the baseline model and end
at the same model recovered from the noisy target, so their endpoint
residuals are identical. The 11-vertex geodesic reduces the discrete metric
path energy by 0.50\% relative to the coordinate-straight route. Parallel transport diagnostics were evaluated along the geodesic pathway-frame stack.}
\label{fig:geodesic}
\end{figure*}

\subsubsection{Sensitivity and identifiability: scope of this calculation}

The autodifferentiated derivatives used here are derivatives of the
Liouvillian and resulting local Duhamel pathway-transport charts. This
benchmark does not yet report a full pixel-resolved spectral Jacobian,
noise-weighted Fisher information matrix, generalized sensitivity modes, or
multi-seed uncertainty intervals. Recovery of one noisy synthetic
realization is therefore a controlled inverse example, not a completed
spectral-identifiability analysis.

\subsection{Recovering site-noise correlations with double-quantum spectroscopy}
\label{sec:dqc-correlated-dephasing}

Can linear absorption and DQC jointly reveal correlations between site-energy fluctuations? In this dimer, linear absorption constrains the local dephasing scale $\gamma$ but is blind to the normalized cross-correlation $\xi$ in the pure-dephasing limit: the ground-to-one-exciton coherence subspace is spanned by site coherences with occupation differences $(1,0)$ and $(0,1)$, for which the cross-covariance term vanishes. DQC accesses the biexciton--ground coherence $|11\rangle\langle00|$, with occupation difference $(1,1)$ and pure-dephasing rate $\gamma(1+\xi)$. Thus, the linear spectrum constrains $\gamma$ while the DQC linewidth carries the correlation dependence, allowing the joint fit to resolve $\xi$. The full complex DQC response also contains $\gamma$-sensitive single-quantum intervals and resolves both parameters on its own in this model; adding linear absorption improves the joint fit's conditioning. We use the spectral-response differential to quantify these sensitivities.

We extend the $\mathrm{su}(2)\times\mathrm{su}(2)$ exciton dimer of
Sec.~\ref{sec:model} by replacing its independent site-dephasing
channels with correlated site-energy fluctuations. The two local
occupation operators $n_i$ couple to stochastic shifts
$\delta\epsilon_i(t)$ through
$H_{\rm noise}(t)=\delta\epsilon_1(t)n_1+\delta\epsilon_2(t)n_2$.
The coherent coupling $J_{12}$, biexciton interaction, transfer, and
population-relaxation channels retain their original form.

Physically, correlated site-energy shifts can arise when both site gaps respond to shared environmental coordinates, such as a common phonon mode or collective protein or solvent motion. A shared mode can shift both gaps, with the relative signs of its couplings determining whether the shifts are positively or negatively correlated. We do not resolve these modes explicitly here; the off-diagonal covariance $K_{12}$ in Eq.~\eqref{eq:dqc-noise} represents their net cross-correlation in the white-noise limit~\cite{AbramaviciusMukamel2011Correlated}.
Related models with correlated environmental fluctuations have been
used to study noise-induced synchronization and entanglement in
coupled oscillators and noise-protected many-body dynamics
\cite{Tyagi2024Huygens,Bittner2025Sync,TyagiBittnerBassler2026}.
Correlated site-energy fluctuations have also been studied through
their signatures in the optical response of excitonic
aggregates~\cite{AbramaviciusMukamel2011Correlated}. For the
Fenna--Matthews--Olson complex, simulations using an experimentally
determined fluctuation spectrum illustrate how environmental and
pigment vibrations enter the modeling of exciton transfer and
coherence~\cite{NalbachBraunThorwart2011FMO}. Here we ask whether the
complex DQC data identify the site-noise covariance.

Finite bath memory can be retained in Gaussian-bath treatments of
optical response~\cite{Tanimura1989}. In a recent 2DES calculation,
Chen and Davidovi\'c showed that bath memory carried across pulse
boundaries can sustain waiting-time cross-peak beats through
population--coherence transfer~\cite{ChenDavidovic2026BathMemory}.
That temporal memory is distinct from the spatial cross-correlation
represented by $\xi$ here. A finite-memory model for the site-gap
fluctuations would take $\delta\omega_1(t)$ and $\delta\omega_2(t)$ to
be correlated Ornstein--Uhlenbeck processes, with
\begin{equation}
C_{ij}(t)\equiv\langle\delta\omega_i(t)\delta\omega_j(0)\rangle
=\sigma_i\sigma_j c_{ij}e^{-|t|/\tau_c},
\end{equation}
with
$c_{11}=c_{22}=1$, $c_{12}=c_{21}=\xi$, and
$\sigma_i^2=C_{ii}(0)$ with $\xi\in[-1,1]$.
When $\xi = 1$, the two white noise terms are fully
correlated and $\xi = -1$, the two noise terms are fully 
anti-correlated.
Following Kubo's stochastic line-shape theory~\cite{Kubo_1962,Kubo_1969}, the line-shape functions for these Gaussian fluctuations are given by

\begin{align}
g_{ij}(t)
&=\int_0^t (t-s)C_{ij}(s)\,ds\nonumber\\
&=\sigma_i\sigma_j c_{ij}\tau_c^2
\left(e^{-t/\tau_c}+\frac{t}{\tau_c}-1\right).
\label{eq:kubo-cross-lineshape}
\end{align}
for $t\ge 0$. The present equations describe correlated diagonal site-gap
fluctuations. Faid and Fox generalized Kubo's 1962 theory using a stochastic
Hermitian Hamiltonian for collision-induced absorber--perturber interactions.
Their extension adds anisotropy in off-diagonal stochastic terms and recovers
Kubo's Lorentzian when those terms vanish. Their parameter $\epsilon$
controls non-Markovianity, with the white-noise limit reached as
$\epsilon\to\infty$~\cite{PhysRevA.34.4286}.
For a coherence with site-occupation difference $\Delta\bm n$, the
accumulated line-shape exponent is
$g_{\Delta\bm n}(t)=\sum_{i,j}\Delta n_i\Delta n_jg_{ij}(t)$, and its
noise-averaged free-induction factor is
$\exp[-g_{\Delta\bm n}(t)]$~\cite{Kubo_1969,AbramaviciusMukamel2011Correlated}. During the DQC
interval, the $|11\rangle\langle00|$ coherence accumulates the sum of
the two gap fluctuations, so its line-shape exponent contains
$g_{11}+g_{22}+2g_{12}$. The cross-correlation therefore changes the
DQC linewidth: positive $\xi$ broadens it, while negative $\xi$
narrows it. The recovery reported here does not fit the finite
correlation time $\tau_c$; it uses the white-noise limit, in which the
integrated gap covariance $K_{ij}=\int_{-\infty}^{\infty}C_{ij}(s)\,ds$
gives $\langle\delta\omega_i(t)\delta\omega_j(t')\rangle
=K_{ij}\delta(t-t')$, with $\hbar=1$. For equal local noise
strengths the ensemble-averaged pure-dephasing generator is
\begin{align}
\mathcal L_\phi\rho
&=-\frac12\sum_{i,j=1}^2
K_{ij}[n_i,[n_j,\rho]],\nonumber\\
K&=\gamma\begin{pmatrix}1&\xi\\ \xi&1\end{pmatrix}.
\label{eq:dqc-noise}
\end{align}
where $n_i$ is the site occupation operator in Eq.~\eqref{eq:dephasing}
and $\xi=K_{12}/\sqrt{K_{11}K_{22}}$ is the normalized cross-covariance.
We vary $\xi$ over $[-1,1]$ at fixed diagonal covariance $\gamma$.
The local noise inputs are independent at $\xi=0$, which recovers
the equal-rate version of the original dephasing model.
Figure~\ref{fig:dqc-noise-model} distinguishes local noise coupling
from cross-correlation between the noise inputs.

\subsubsection{Coherence selection and linewidth}

Double-quantum coherence pathways have also been used in pulsed ESR to
obtain interaction-sensitive two-dimensional signals, including
interspin-distance and orientational-correlation information
~\cite{SaxenaFreed1997DQC,BorbatFreed1999MQESR,BorbatFreed2000DQCReview,MisraBorbatFreed2009DQC}.
In the optical dimer studied here, the corresponding DQC pathway is
sensitive to cross-correlated site-energy fluctuations through the
biexciton--ground coherence.

For a site-basis coherence, the decay rate is
$\tfrac12\Delta\bm n^{\mathsf T}K\Delta\bm n$, where $\Delta\bm n$
is the ket-minus-bra occupation difference. The cross term
vanishes on both ground-to-single-exciton coherences and hence on
the entire subspace they span. Excitonic coupling mixes these
coherences within that subspace, so the linear absorption
derivative with respect to $\xi$ vanishes at every frequency.

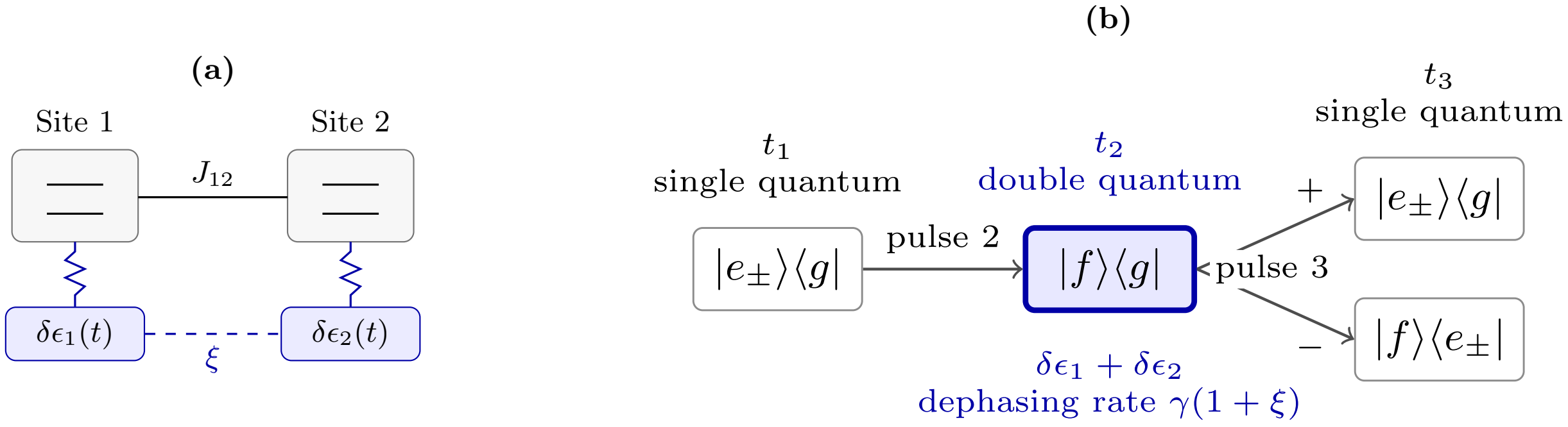
\begin{figure*}[t]
\centering
\begin{minipage}[c]{0.43\textwidth}
\centering
\textbf{(a)}\par\smallskip
\begin{tikzpicture}[x=1cm,y=1cm,font=\small]
\foreach \x/\i in {-1.42/1,1.42/2} {
  \draw[rounded corners=3pt,draw=black!55,fill=black!3]
    (\x-0.65,0) rectangle (\x+0.65,0.95);
  \draw[semithick] (\x-0.29,0.29) -- (\x+0.29,0.29);
  \draw[semithick] (\x-0.29,0.59) -- (\x+0.29,0.59);
  \node[above=2pt] at (\x,0.95) {Site \i};
  \draw[blue!65!black,semithick] (\x,0) -- (\x,-0.10)
    -- ++(-0.10,-0.09) -- ++(0.20,-0.09) -- ++(-0.20,-0.09)
    -- ++(0.20,-0.09) -- ++(-0.10,-0.09) -- (\x,-0.67);
  \node[draw=blue!65!black,fill=blue!8,rounded corners=3pt,
        minimum width=1.43cm,minimum height=0.55cm] (noise\i)
    at (\x,-0.95) {$\delta\epsilon_\i(t)$};
}
\draw[semithick] (-0.77,0.46) -- node[above] {$J_{12}$} (0.77,0.46);
\draw[blue!65!black,semithick,dashed] (noise1.east) --
  node[below] {$\xi$} (noise2.west);
\end{tikzpicture}
\end{minipage}\hfill
\begin{minipage}[c]{0.54\textwidth}
\centering
\textbf{(b)}\par\smallskip
\resizebox{\linewidth}{!}{%
\begin{tikzpicture}[
  x=1cm,y=1cm,
  state/.style={draw=black!45,rounded corners=2pt,minimum width=1.27cm,
                minimum height=0.62cm,inner sep=2pt,font=\small},
  pulse/.style={->,semithick,draw=black!70},
  interval/.style={font=\scriptsize,align=center}
]
\node[state] (one) at (-2.5,0) {$|e_\pm\rangle\langle g|$};
\node[state,draw=blue!65!black,fill=blue!9,very thick] (two) at (0,0)
  {$|f\rangle\langle g|$};
\node[state] (outa) at (2.48,0.53) {$|e_\pm\rangle\langle g|$};
\node[state] (outb) at (2.48,-0.53) {$|f\rangle\langle e_\pm|$};
\node[interval,above=3pt] at (one.north) {$t_1$\\single quantum};
\node[interval,above=3pt,text=blue!65!black] at (two.north)
  {$t_2$\\double quantum};
\node[interval,above=3pt] at (outa.north) {$t_3$\\single quantum};
\draw[pulse] (one.east) -- node[above,font=\scriptsize] {pulse 2} (two.west);
\draw[pulse] (two.east) -- node[pos=0.72,above,font=\scriptsize] {$+$} (outa.west);
\draw[pulse] (two.east) -- node[pos=0.72,below,font=\scriptsize] {$-$} (outb.west);
\node[font=\scriptsize,fill=white,inner sep=1pt] at (1.22,0) {pulse 3};
\node[interval,below=5pt,text=blue!65!black] at (two.south)
  {$\delta\epsilon_1+\delta\epsilon_2$\\
   dephasing rate $\gamma(1+\xi)$};
\end{tikzpicture}}
\end{minipage}
\caption{Correlated site-energy fluctuations and the DQC coherence pathway.
(a) Local coupling of each site through $n_i$ to its energy fluctuation;
the dashed connector denotes cross-correlation $\xi$, and the solid
connector denotes coherent exciton transfer $J_{12}$. (b) Coherences in
the phase-matched signal $+\mathbf k_1+\mathbf k_2-\mathbf k_3$.
Pulse 1 creates a ground--exciton coherence and pulse 2 accesses the
biexciton--ground coherence $|f\rangle\langle g|$, where
$|f\rangle=|11\rangle$ and $|g\rangle=|00\rangle$. During $t_2$,
this coherence samples the sum of site-energy fluctuations and dephases
at rate $\gamma(1+\xi)$. Pulse 3 creates the emitting coherences
$|e_\pm\rangle\langle g|$ and $|f\rangle\langle e_\pm|$ on the ket
and bra; their amplitudes enter with opposite dipole-commutator signs
and interfere.}
\label{fig:dqc-noise-model}
\end{figure*}

In the double-quantum coherence (DQC) sector~\cite{Kim2009DQC,Abramavicius2009Multidimensional},
the second pulse
creates the biexciton--ground coherence $|11\rangle\langle00|$.
During the second interval this coherence samples the sum of the
two site-energy fluctuations. Its occupation difference is
$\Delta\bm n=(1,1)^{\mathsf T}$, giving a homogeneous half-width
$\gamma(1+\xi)$ is the pure-dephasing contribution to the
double-quantum homogeneous half-width; population relaxation and the
numerical resolvent broadening add to the total width in the simulated
response. Positive correlations broaden the line and
anticorrelations narrow it. The DQC linewidth therefore responds to
a noise parameter that is invisible to linear absorption in this limit.
The DQC coherence pathway is shown in Fig.~\ref{fig:dqc-noise-model}(b).

\subsubsection{Frequency-resolved sensitivity}

For an isolated, area-normalized absorptive double-quantum line,
let $a=1+\xi>0$ and $u=(\Omega_2-\omega_f)/\gamma$, where $\Omega_2$
is conjugate to the second interval and $\omega_f$ is the biexciton
frequency. The dimensionless line and its squared sensitivity are
\begin{align}
r(u)&=\frac{a}{\pi(u^2+a^2)},\\
|\partial_\xi r(u)|^2
&=\frac{(u^2-a^2)^2}{\pi^2(u^2+a^2)^4}.
\end{align}
The squared derivative is largest at line center and vanishes one
half-width away on either side, at $|u|=a$. This gives a concrete
criterion for choosing both the optical sector and the frequency
window before a fit.

If the overall dephasing scale $\gamma$ is also unknown, the isolated
line in physical frequency constrains only the product
$\gamma(1+\xi)$. Its derivatives with respect to $\gamma$ and $\xi$
are then collinear. Combining DQC with a measurement sensitive to
$\gamma$, such as linear absorption in the model above, supplies an
independent constraint.

The geometric distinction can be stated in terms of the differential
of the observable map. For a spectral data vector $S$ with a positive
weight matrix $W$, define the pullback Gram matrix on model space by
\begin{equation}
g^{\mathrm{obs}}_{\mu\nu}
=\operatorname{Re}\big[(\partial_\mu S)^\dagger
 W(\partial_\nu S)\big].
\end{equation}
The null directions of this metric are parameter displacements that
produce no first-order change in the measured data~\cite{Transtrum2011Geometry}. Linear absorption
annihilates $\partial_\xi$. The isolated double-quantum line sees
$\partial_\xi$ but has a null direction satisfying
$(1+\xi)\,d\gamma+\gamma\,d\xi=0$. Stacking the two observables gives
rank two on the $(\gamma,\xi)$ plane wherever the linear spectrum
responds to $\gamma$ and the sampled double-quantum line responds to
$\xi$. The rank is invariant under smooth, invertible changes of
model coordinates. The state--generator metric of Sec.~\ref{sec:theory}
measures distances between models, while this observable metric
diagnoses which model differences a measurement can resolve.

\subsubsection{Synthetic recovery from the full complex response}

We retain the dimer Hamiltonian and the transfer and population-relaxation
channels, replace the two local dephasing rates by Eq.~\eqref{eq:dqc-noise},
and fit only $\gamma$ and $\xi$. The other model parameters and the
relative complex amplitudes are fixed. We use an H-aggregate dimer with positive coupling
$J_{12}=0.036>0$ and a resolvent broadening of $0.003$ in site-1
frequency units. The targets have $\gamma=0.026$ and
$\xi\in\{0.60,-0.55,0\}$. Each fit starts at
$(\gamma,\xi)=(0.016,0)$. Linear absorption is sampled on 61 frequencies.
For DQC we sum the signed $+\mathbf k_1+\mathbf k_2-\mathbf k_3$
pathways coherently. Let $R_{\mathrm{DQC}}^{(3)}$ denote this time-domain
response. The fitted observable Fourier transforms all three intervals:
\begin{equation}
\begin{aligned}
S_{\mathrm{DQC}}^{(3)}(\omega_3,\Omega_2,\omega_1)
&=\int_0^\infty d\tau_1
  \int_0^\infty d\tau_2
  \int_0^\infty d\tau_3\\
&\quad\times R_{\mathrm{DQC}}^{(3)}(\tau_3,\tau_2,\tau_1)\\
&\quad\times
\exp\!\left[i(\omega_1\tau_1+\Omega_2\tau_2+\omega_3\tau_3)\right].
\end{aligned}
\label{eq:dqc-three-frequency}
\end{equation}
Here $\omega_1$, $\Omega_2$, and $\omega_3$ are conjugate to
the first single-quantum, double-quantum, and final single-quantum intervals,
respectively. The fit samples three $\omega_1$ frequencies, 41 $\Omega_2$
frequencies, and three $\omega_3$ frequencies, so the double-quantum interval
$\tau_2$ is resolved spectrally in the fitted three-frequency response.
We compare linear-only, DQC-only, and joint fits. The joint fit stacks
two separate synthetic observables from the same dimer model: the
first-order linear spectrum and the third-order DQC spectrum. Each
contributes its own real and imaginary residual, weighted by the inverse
squared norm of its data vector. This gives the sectors equal
influence after separate normalization and fixes their relative complex
amplitudes; it does not model uncertainty in cross-sector calibration or
phase. The added noise is independent across pixels and sectors, rather
than sampled from an experimental covariance model. For the noisy runs we compute $A_{\rm rms}$ from
Eq.~\eqref{eq:target-rms} separately for the noiseless linear and DQC
data vectors. Each real and imaginary component receives independent
zero-mean Gaussian noise with standard deviation
$\sigma=0.01 A_{\rm rms}/\sqrt{2}$, with independent draws across
samples and sectors. Thus the ensemble RMS magnitude of the complex
perturbation is $1\%$ of that sector's noiseless RMS amplitude, and
the componentwise standard deviation is approximately $0.707\%$.
We use one realization per target. The quoted percentage sets the
noise distribution, and the realized sample RMS can vary.

\begin{figure*}[t]
\centering
\includegraphics[width=\textwidth]{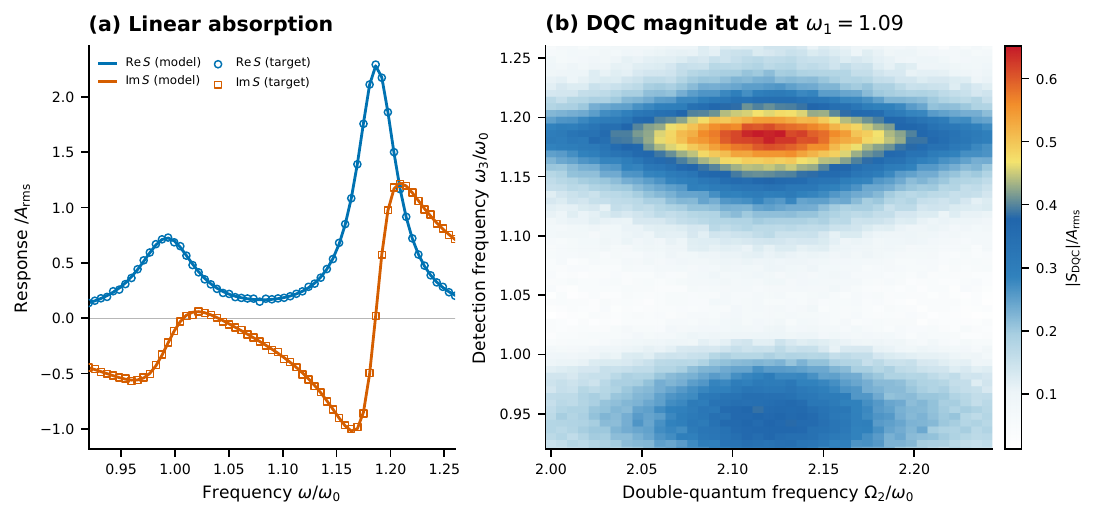}
\caption{Linear absorption and an expanded-grid DQC display for the
positive-correlation H-aggregate case $\gamma=0.026$, $\xi=0.60$, with
$1\%$ expected complex RMS noise. (a) Real and imaginary components of the
linear-spectrum fit target; solid curves show the noiseless response and
open markers the noisy target. (b) Absolute value of the DQC response
re-evaluated at $\omega_1=1.09$ on the display grid, plotted against
$\Omega_2$ and $\omega_3$. The $\omega_3$ axis uses the same 61-point
range, $0.92$--$1.26$, as the linear spectrum. Colors are normalized by
the noiseless DQC RMS on this expanded display grid. Panel (b) is
illustrative and is not the pixel array used in the inverse fit. The
exact fit-grid DQC quadratures are shown in Supporting Information
Fig.~S1; the fit uses the full complex $3\times41\times3$ DQC data.}
\label{fig:dqc-target-spectra}
\end{figure*}

Figure~\ref{fig:dqc-target-spectra} shows the noisy positive-correlation target in panel (a) and an expanded-grid DQC display slice in panel (b). The slice is re-evaluated at the same target parameters, at $\omega_1=1.09$, on a 61-point $\omega_3$ grid spanning the linear spectrum's range. It is provided to show the DQC response across that frequency window; its pixels are not the DQC data vector used in the fit. The fit uses the original $3\times41\times3$ grid, whose exact noisy-target quadratures are shown in Supporting Information Fig.~S1. The display slice has the same expected noise level, but its sampled noise values need not coincide with the fit-grid realization.

\begin{figure*}[t]
\centering
\includegraphics[width=0.70\textwidth]{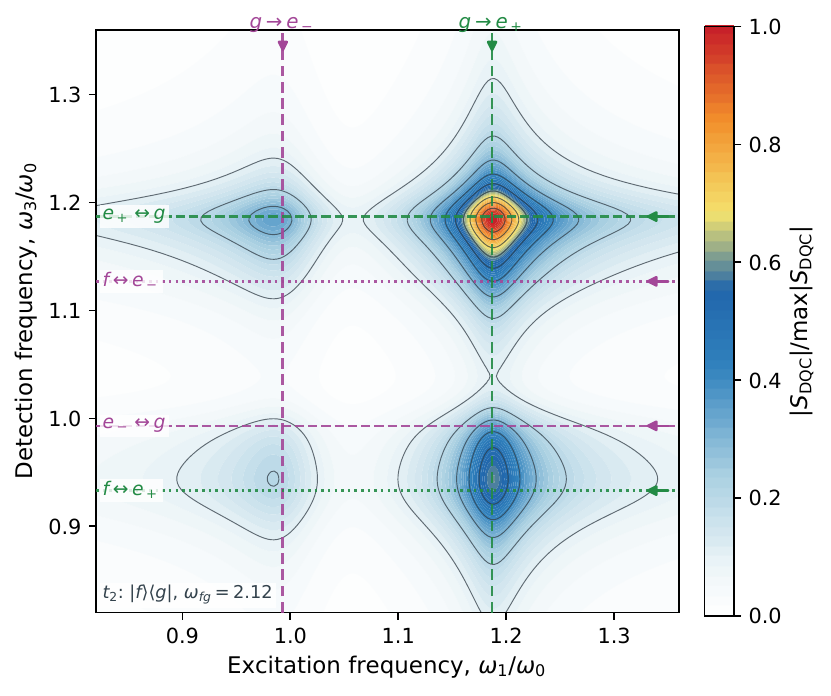}
\caption{Fixed-$t_2$ DQC excitation--detection spectrum for the positive-correlation H-aggregate target, with $J_{12}=0.036$, $\gamma=0.026$, and $\xi=0.60$. The $+\mathbf k_1+\mathbf k_2-\mathbf k_3$ pathways are summed coherently. The response is Fourier transformed over $t_1$ and $t_3$ while $t_2=1.0$ model time unit is held fixed. Magenta and green guides mark the $e_-$ and $e_+$ branches: $g\to e_\pm$ excitation transitions along $\omega_1$, and $e_\pm\leftrightarrow g$ and $e_\pm\leftrightarrow f$ detection transitions along $\omega_3$. The double-quantum coherence $|f\rangle\langle g|$ evolves during $t_2$ with $\omega_{fg}=2.12$. Color shows $|S_{\mathrm{DQC}}|$ normalized by its maximum over $0.82\leq\omega_1,\omega_3\leq1.36$; contours indicate equal magnitude. The map is a noiseless illustration, not the data vector used for the three-frequency inverse fit.}
\label{fig:dqc-fixed-t2}
\end{figure*}

For comparison, Fig.~\ref{fig:dqc-fixed-t2} shows the same
positive-correlation target at a fixed double-quantum evolution time $t_2$.
Following the fixed-$t_2$ excitation--detection convention used in
fluorescence-detected DQC spectroscopy~\cite{Karki2019BeforeForster}, we
Fourier transform only $t_1$ and $t_3$:
\begin{equation}
\begin{aligned}
S_{\mathrm{DQC}}^{(3)}(\omega_3,t_2,\omega_1)
&=\int_0^\infty d\tau_1\int_0^\infty d\tau_3\,
R_{\mathrm{DQC}}^{(3)}(\tau_3,t_2,\tau_1)\\
&\qquad\times\exp\!\left[i(\omega_1\tau_1+\omega_3\tau_3)\right].
\end{aligned}
\label{eq:dqc-fixed-t2-transform}
\end{equation}
This two-frequency map leaves the double-quantum evolution time
untransformed. It is a noiseless illustration; the inverse recovery uses the
full complex three-frequency DQC data in Eq.~\eqref{eq:dqc-three-frequency}.

In this correlated-dephasing fit, both SAKE and SAKE-DT use the
same recentered third-order Duhamel response expansion, summed-spectrum
objective, and direct-spectrum acceptance check. SAKE parameterizes trial
steps in the scaled controls. SAKE-DT uses the geodesic coordinates
$\sqrt{\gamma(1+\xi)}$ and $\sqrt{\gamma(1-\xi)}$, proportional to the
common and differential Lindblad jump amplitudes. With centered occupation
operators and a constant stationary state, the selected metric is
Euclidean in these coordinates up to an overall constant, so each accepted
local segment is a geodesic in this metric. The fixed-reference pathway
projection in Eq.~\eqref{eq:pathway-projection} is evaluated separately
to diagnose pathway-frame reconstruction along a route; it does not change
the fit objective or acceptance rule. Neither optimizer uses the target
parameters to propose or terminate updates.

\begin{table}[t]
\caption{Estimates from synthetic H-aggregate spectra with $1\%$ RMS
complex noise. Relative error is $|\widehat{\xi}-\xi|/|\xi|$ for nonzero
$\xi$; it is undefined at $\xi=0$. Linear-only fits have zero sensitivity
to $\xi$ and retain their initial value of zero.}
\label{tab:dqc-recovery}
\begin{ruledtabular}
\begin{tabular}{rlrr}
True $\xi$ & Fit & Estimate & Rel. error (\%)\\
\hline
$ 0.60$ & DQC-only SAKE & $0.59795$ & 0.34\\
$ 0.60$ & Joint SAKE & $0.59819$ & 0.30\\
$ 0.60$ & Joint SAKE-DT & $0.59819$ & 0.30\\
$-0.55$ & DQC-only SAKE & $-0.54931$ & 0.13\\
$-0.55$ & Joint SAKE & $-0.55054$ & 0.10\\
$-0.55$ & Joint SAKE-DT & $-0.55054$ & 0.10\\
$ 0.00$ & DQC-only SAKE & $-0.00178$ & --\\
$ 0.00$ & Joint SAKE & $-0.00221$ & --\\
$ 0.00$ & Joint SAKE-DT & $-0.00221$ & --\\
\end{tabular}
\end{ruledtabular}
\end{table}

The full complex DQC spectrum alone recovers both $\gamma$ and $\xi$
for all three synthetic targets. With $1\%$ RMS noise, the DQC-only
SAKE estimates have relative error below $0.4\%$ for nonzero $\xi$;
for $\xi=0$, the absolute deviation is $0.00178$. The
$\gamma$ estimates differ from the true value by less than
$2\times10^{-5}$, or $0.08\%$ of $\gamma=0.026$. The spectral
Jacobian has rank two. This denotes local algebraic
identifiability for the specified deterministic model and sampling grid,
not a finite-sample confidence statement. The double-quantum
interval constrains $\gamma(1+\xi)$ through its pure-dephasing linewidth,
while the first and third intervals contain single-quantum linewidth
information that constrains $\gamma$ independently of $\xi$. Resolving
all three intervals therefore supplies two independent sensitivities
within one nonlinear measurement.

\begin{figure}[t]
\centering
\includegraphics[width=\columnwidth]{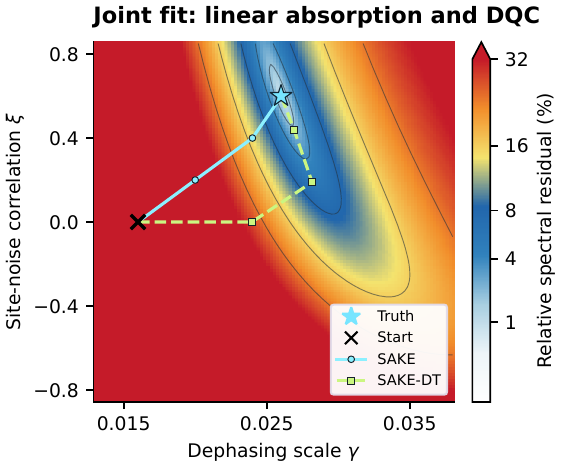}
\caption{Joint fit to separate synthetic linear absorption and DQC
spectra with $1\%$ RMS complex noise. Colors show the relative spectral
residual and the curves connect accepted SAKE and SAKE-DT iterates.
The black cross marks the common start $(\gamma,\xi)=(0.016,0)$ and the
star marks the synthetic truth $(0.026,0.60)$. Both fits converge to
$\widehat{\xi}=0.59819$ at the precision shown.}
\label{fig:dqc-joint-fit}
\end{figure}

Adding the separate linear observable raises the smallest singular
value of the normalized spectral Jacobian by approximately
$16$--$19\%$ in the coordinates $(\gamma/0.02,\xi)$. This
increase is conditional on the stated coordinate scaling and separate
sector normalization; it is not an uncertainty reduction that transfers
directly to an experiment. Both joint
fits reproduce the direct least-squares solution. With noise, they
recover nonzero $\xi$ with relative error below $0.42\%$; for $\xi=0$,
the absolute deviation is $0.00221$. Without noise, the estimates
agree to numerical precision.
The observable Gram matrix identifies the parameter combinations
that each measurement can resolve, and the state--generator metric
determines the SAKE-DT update paths. For the noisy $\xi=0.60$ target,
SAKE increases $\gamma$ and $\xi$ together from the initial model.
SAKE-DT first increases $\gamma$ at nearly fixed $\xi$ and then turns
toward the same fitted minimum. Equal changes in the common and
differential jump amplitudes at the uncorrelated starting point raise
the overall dephasing scale while preserving $\xi=0$. The two fits
thus recover the same model along distinct routes
(Fig.~\ref{fig:dqc-joint-fit}).

This benchmark shows that SAKE and SAKE-DT can use spectral data to
infer a microscopic property of the environment: the sign and
magnitude of the correlation between site-energy fluctuations. The
response Jacobian identifies which data carry that information.
Linear absorption leaves the correlation undetermined, whereas the
full complex DQC response resolves it together with the local
dephasing scale in this dimer model.

We also transported the DQC pathway frame along the geodesic from the
initial model to each fitted endpoint using 17 vertices. The
common-reference reconstruction of the complex DQC spectrum incurred
relative errors of $9$--$26\%$, despite small rotations between adjacent
pathway subspaces. The successful inversions use recentered spectral
expansions with direct acceptance checks. The fixed-reference error
shows the limitation of reconstructing the new spectral line shape
from the initial pathway frame over the entire displacement.

\section{Discussion and conclusions}
\label{sec:conclusions}

A spectral inverse problem asks both which properties the data can
resolve and how to reach a model that reproduces those data. We addressed
these questions with two geometric objects. The spectral Jacobian and
its pullback Gram matrix identify locally distinguishable parameter
combinations for a specified measurement. The state--generator metric
measures changes in the physical model and defines geodesics between
models. SAKE supplies local response derivatives for the inverse fit,
and SAKE-DT uses the state--generator geometry to construct the updates
in the correlated-dephasing benchmark.

The clearest consequence is that a single full complex double-quantum
coherence (DQC) data set can resolve the local dephasing scale $\gamma$
and the sign and magnitude of the site-noise correlation $\xi$ in the
synthetic dimer. The biexciton--ground coherence during $t_2$ accumulates
phase from the sum of the two site-energy fluctuations and contributes a
pure-dephasing linewidth proportional to $\gamma(1+\xi)$. The
single-quantum intervals supply independent information about $\gamma$,
so fitting the full DQC response separates two parameters that are
degenerate in the isolated double-quantum linewidth. Linear absorption
has an exact null direction along $\xi$ in this model. Adding it as a
separate observable nevertheless improves the conditioning of the
joint fit by constraining $\gamma$. At the tested $1\%$ complex noise
level, the joint fits recovered nonzero $\xi$ with relative error below
$0.42\%$; for the zero-correlation target, the absolute deviation was
$0.00221$. The rank of the response Jacobian thus gives a practical
criterion for deciding whether an additional measurement is needed to
infer a microscopic property of the environment.

This also points toward measurement design. For a candidate model
and set of observables, the singular directions of the spectral Jacobian
identify which parameter combinations remain hidden and which additional
sector or waiting time could constrain them. Here, DQC supplies sensitivity
to the site-noise correlation that linear absorption lacks, while linear
absorption adds a direction that improves the joint conditioning. Extending
this analysis across pulse sequences, waiting times, polarization
combinations, and detection windows could help choose measurements for
mechanistic discrimination before a large experimental data set is collected.
The present work establishes the ingredients for that design loop in a
controlled model; optimizing an experimental protocol is a next step.

The two benchmarks also show where the choice of geometry matters.
In the four-parameter exciton-dimer recovery, the fixed-endpoint
geodesic reduced the discrete path energy by about $0.50\%$ relative to
linear interpolation in the chosen controls. Both paths end at the
same fitted model. For correlated dephasing, SAKE and SAKE-DT reached
the same least-squares solution along visibly different optimizer
trajectories. Starting from $\xi=0$, the geometry-based fit first raised
the overall dephasing strength with little change in $\xi$, then
turned toward the fitted correlation. This behavior has a physical
interpretation in terms of common and differential jump amplitudes.
The fit residual is set by the data and forward model, while the metric
sets how model displacements are compared along the route.

The two transport constructions therefore answer complementary
questions. Tangent-vector transport compares directions in the physical
model manifold; pathway-frame transport tracks how the optical response is
redistributed among Liouville pathways. In the DQC benchmark, reconstructing
the displaced spectrum from a single fixed pathway frame produced
$9$--$26\%$ relative error, whereas the successful inversions recentered
their local expansions and checked each proposal against direct spectra.
This makes response-basis drift visible as a diagnostic in its own right.
Together, the metric route and pathway transport connect a numerical fit to
two interpretable changes: how the model moves and how its spectral
contributions evolve.

These recovery tests establish a matched-model proof of
principle. We have not established practical identifiability from
experimental spectra, robustness to model misspecification, or performance
against non-Markovian dynamics. Applying the method to measurements will
require the forward model and objective to account for uncertain relative
amplitudes and phases, finite pulse effects, detector response, and
correlated experimental noise. Such nuisance parameters can be included
in the spectral Jacobian; its weighted singular directions can then test
whether the chosen data separate site-noise correlations from calibration
and linewidth effects before a fit is interpreted. Repeated noise
realizations, multiple starting models, and plausible alternative forward
models will be needed to turn a successful fit into defensible uncertainty
estimates.

A separate extension is to allow correlations between the system and
its environment at preparation. Paz-Silva, Hall, and Wiseman showed
that reduced dynamics for a family of local preparations of an
initially correlated joint state can be described by a set of
completely positive maps and characterized through local
operations~\cite{PazSilvaHallWiseman2019}. Such initial correlations
would enter the forward model through the preparation and subsequent
dynamics. The parameter $\xi$ studied here instead specifies the
cross-covariance of the two stochastic site-energy shifts. Distinguishing
these mechanisms matters experimentally: initial system--environment
correlations alter the prepared state and its evolution, whereas $\xi$
changes the correlated fluctuations sampled during the optical sequence.
A model that includes both could test whether their signatures can be
separated by changing preparation or pulse sequence.

The inverse-problem framework is not tied to a two-site
electronic Hilbert space. Larger aggregates and explicit vibronic states
can be incorporated by expanding the state space and differentiable
forward model; the local response expansion, sensitivity analysis, and
direct spectral checks retain the same roles. Such extensions will increase
the computational and identifiability challenges, which makes the geometric
diagnostics more valuable. A genuinely non-Markovian bath requires a
forward solver that represents memory and has not yet been tested here.

The broader opportunity is to use complex nonlinear spectra to
infer the statistical structure of a molecular environment alongside the
electronic model it acts on. We envision a workflow that connects a measured
spectral feature to the pathway that carries it, the parameter combination
that controls it, and the additional measurement that could distinguish
competing mechanisms. If validated on experimental data, this approach could
make mechanistic interpretation more quantitative, expose when a spectrum
does not support a unique explanation, and guide the next measurement
accordingly.

\section*{Supporting Information}
The accompanying Supporting Information provides a user's guide to
installing SAKE-DT, adapting the workflow to a new spectroscopic model,
and reproducing the benchmark calculations.

\begin{acknowledgments}
CSA acknowledges funding from the Government of Canada (Canada Excellence Research Chair CERC-2022-00055),  
from the Institut Courtois, Facult\'e des arts et des sciences, Universit\'e de Montr\'eal (Chaire de recherche de direction de l'Institut Courtois) and from the Natural Science and Engineering Research Council of Canada (NSERC Discovery Grant RGPIN-2024-05893). 
ERB acknowledges funding from the National Science Foundation (CHE-2404788), Robert A.\ Welch Foundation (E-1337), and the U.S. Department of Energy, Office of Science, under Award No. DE-SC0025706. ERB gratefully acknowledges funding from IVADO for a Visiting Professorship at the Institut Courtois, Universit\'e de Montr\'eal. 
\end{acknowledgments}

\section*{Data availability}

The consolidated code and data release, including the SAKE-DT source modules, seven Jupyter notebooks, production scripts, machine-readable numerical results, and reproduction instructions, is available in the release directory at
\url{https://github.com/ebitnet65/Duhamel_Transport/tree/codex/sake-dt-zenodo-data-release/data_repository/SAKE-DT-Zenodo-Release}.
The same release is archived at Zenodo under DOI
\url{https://doi.org/10.5281/zenodo.25068621}. The included scripts and
numerical results support regeneration of the manuscript and Supporting
Information figures and convergence tables.

\appendix

\section{Diagnostic figures for the exciton-dimer recovery}
\label{app:recovery-diagnostics}
\setcounter{figure}{0}
\renewcommand{\thefigure}{A\arabic{figure}}

\subsection{Starting and target spectra on a finer grid}

\begin{figure*}[t]
\includegraphics[width=0.88\textwidth]{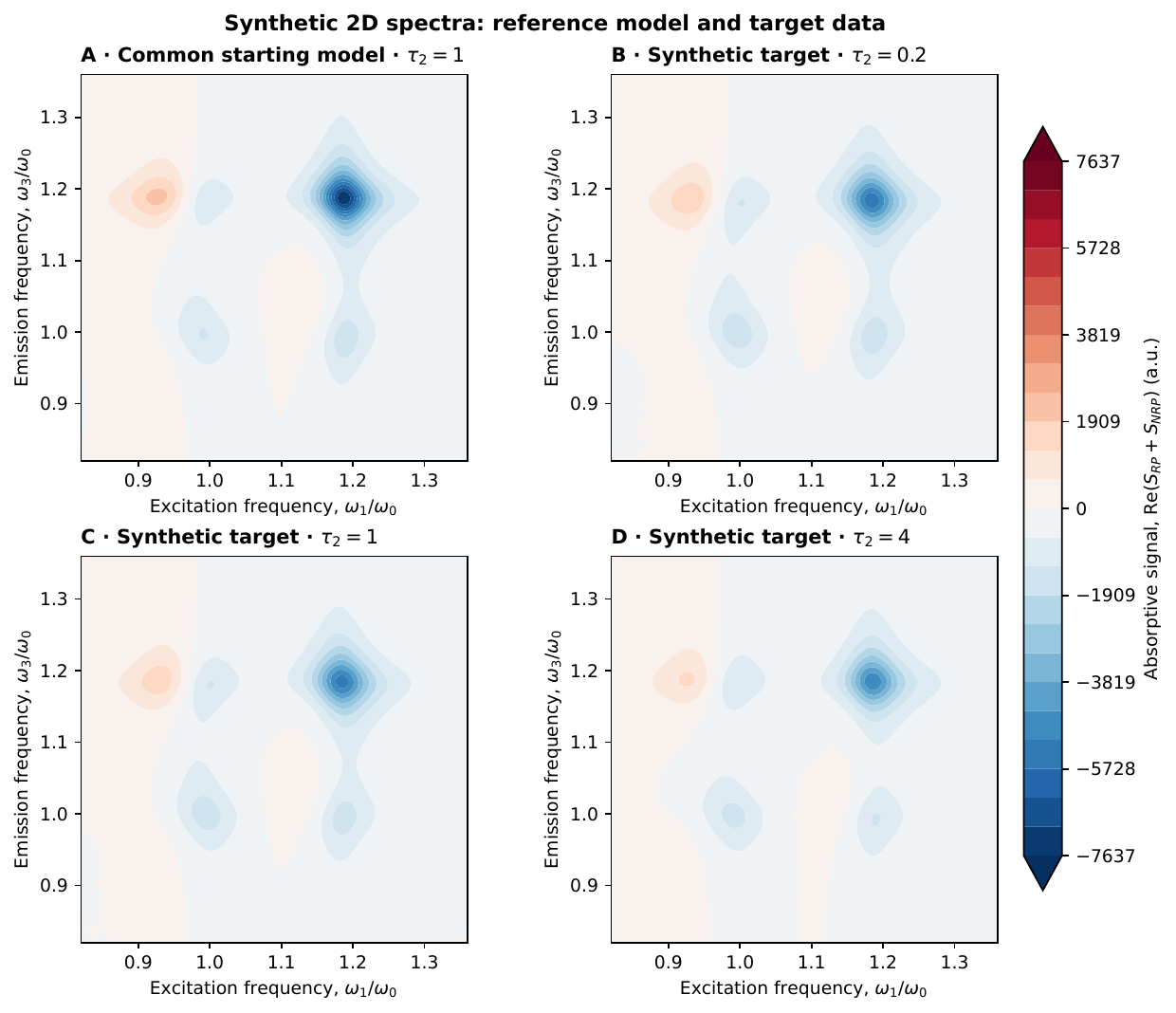}
\caption{Synthetic experimental target spectra and common starting model. Panel (a) is the baseline prediction at dimensionless waiting time $\tau_2=1$; panels (b)--(d) are the noisy synthetic target data at $\tau_2=0.2$, 1, and 4. The frequency axes are $\omega_1/\omega_0$ and $\omega_3/\omega_0$; all maps show $\mathrm{Re}(S_{\mathrm{RP}}+S_{\mathrm{NRP}})$ on one signed color scale. Targets were formed from the direct truth response on a $101\times101$ grid spanning $\omega/\omega_0=0.82$--1.36, with $\eta/\omega_0=0.02$, then independently perturbed in real and imaginary components by Gaussian noise with standard deviation 0.2\% of the target complex RMS (seed 20261207). The inverse recovery in Sec.~\ref{sec:results} uses a $17\times17$ grid; this panel set is a finer-grid visualization of the same fixed truth parameters and scaled waiting times. Since $\omega_0=1$ in the chosen units, all plotted numerical coordinates and all calculations are unchanged.}
\label{fig:target-spectra}
\end{figure*}

Figure~\ref{fig:target-spectra} shows the three target maps alongside the common starting prediction. Here the target denotes synthetic experimental data: the truth model response is perturbed with a reproducible complex Gaussian noise realization. For visual clarity, frequencies and times are labeled in dimensionless units set by the uncoupled exciton frequency $\omega_0=1$. The figure uses a $101\times101$ frequency grid; the inverse fit and parameter values reported in Sec.~\ref{sec:results} use the $17\times17$ grid defined in Sec.~\ref{sec:protocol}. The displayed targets therefore illustrate the same truth parameters and waiting times at higher frequency resolution, rather than the exact pixel array used by the optimizer.

\subsection{Common-start pathway mixing}

\begin{figure*}[t]
\includegraphics[width=\textwidth]{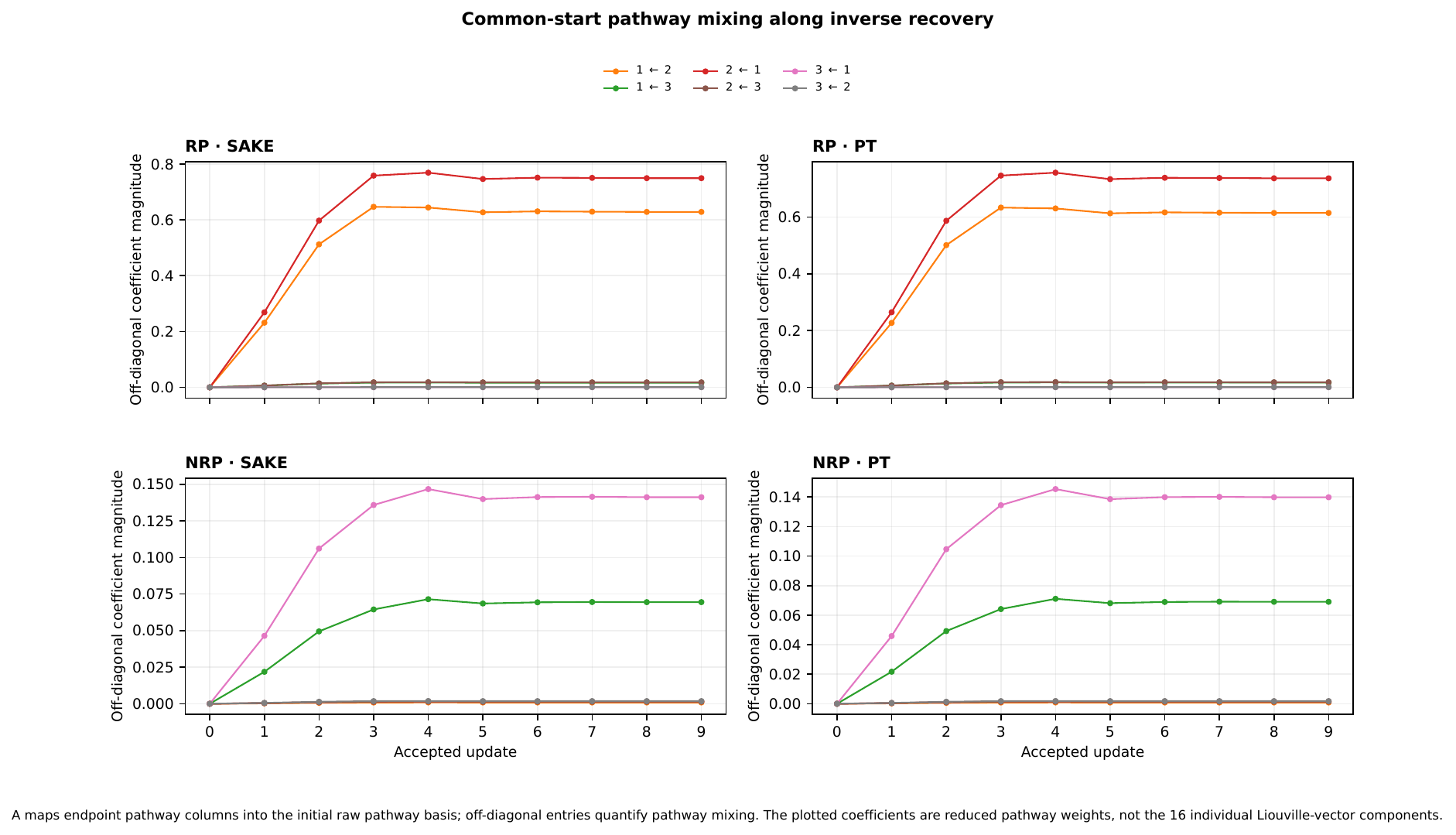}
\caption{Common-start pathway mixing along inverse recovery at the waiting
time nearest $t_2=1$. Off-diagonal coefficient magnitudes are shown for RP
(top row) and NRP (bottom row), comparing accumulated third-order SAKE maps
(left column) and parallel-transport maps (right column). Three independent
pathway channels are retained in each sector. These are reduced pathway
coefficients, not weights of the 16 Liouville-vector components, and their
individual values are gauge dependent.}
\label{fig:pathway-mixing}
\end{figure*}

Figure~\ref{fig:pathway-mixing} displays the magnitudes of off-diagonal
coefficients in the maps from the common initial raw pathway coordinates to
the endpoint pathway coordinates. The plot is shown at the waiting time
nearest $t_2=1$ and separately for RP and NRP. These coefficients illustrate
how the reduced pathway coordinates mix as the model changes. Their values
depend on the pathway basis and gauge; the figure therefore compares
transported representations rather than assigning invariant microscopic
weights to individual pathways.

\bibliographystyle{apsrev4-2}

\end{document}